\documentclass[reprint,superscriptaddress,amsmath,amssymb,aps,longbibliography,prx]{revtex4-2}

\usepackage{graphicx}
\graphicspath{ {./figures/}}
\usepackage[dvipsnames]{xcolor}
\usepackage{tikz}
\usetikzlibrary{decorations.markings, arrows,arrows.meta}
\usepackage[colorlinks=true,pdfpagelabels=false]{hyperref} 
\hypersetup{urlcolor=blue,linkcolor=violet,citecolor=blue}
\usepackage{physics}
\usepackage{mathtools}
\usepackage{times}
\usepackage{orcidlink}
\usepackage{placeins}
\usepackage{amsthm}
\usepackage[nameinlink,capitalize]{cleveref}

\usepackage[caption=false]{subfig}

\begin{document}

\title{Charged  Glass Mechanism of Strange Metallicity in High-Temperature Superconductors}

\author{Victor Galitski}
\affiliation{Joint Quantum Institute, Department of Physics, University of Maryland, College Park, MD 20742, USA}

\begin{abstract}
A theory of strange metals in high-temperature superconducting cuprates is presented.  Its central ingredient is the charge disorder of the dopants, which pins charged N\'eel domain walls into a glass.  The glass rearrangements are shown to behave as two-level systems with approximately flat density of states. First, we demonstrate that a hole strongly binds to a domain wall and calculate the wall energy as a function of the linear density of interacting holes. The wall becomes energetically favorable at about 1/3 linear filling.  As more carriers are added, the density of holes on the walls saturates. Further doping produces itinerant carriers between the walls. The
na\"ive Luttinger theorem is violated for them, since some holes are ``eaten up'' by the walls. The nearest-neighbor hops are suppressed by the short-range N\'eel order, which leads to a pseudogap at the antinodes. We then examine the energetics of the walls in a random potential of the dopants using classical Monte-Carlo annealing to find the local glassy minima and low-energy hole moves. A central result of the paper is that the density-of-states of the wall moves is remarkably flat down to very low temperatures (cut off only by the system size). The flatness appears largely independent of the model (we varied constraints on the wall shapes and  screening properties). We then requantize the holes to examine their low-energy glassy moves, which leads to the standard picture of two-level systems (TLSs). This naturally leads to linear-in-$T$ heat capacity and resistivity  - the strange metal. Mass renormalization of the pseudogapped holes gives rise to an additional logarithmic correction to the specific heat - the ``marginal Fermi liquid.''  Finally, we show that  interactions between the TLSs mediated by the itinerant holes result in a Lorentzian distribution of TLS asymmetries [Galitski and Larkin, Phys. Rev.~B~{\bf 66}, 064526 (2002)], whose low-energy density of states does not depend on the TLS number. When these interactions dominate, this leads to the Planckian coefficient universally of order one by the same mechanism that was proposed to explain the universality of glasses [Yu and Leggett, Comments Condens. Matter Phys.~{\bf 14}, 231 (1988)].
\end{abstract}

\maketitle

There are many materials which exhibit superconductivity in close proximity to magnetic orders. High-temperature superconducting cuprates are among the first discovered classes of such materials, the most studied, and arguably the least understood. Apart from the superconductivity itself, cuprates host other puzzling effects such as non-Fermi liquid behavior and the pseudogap.

This paper proposes a theory which may connect the key anomalous phenomena through the same ingredient: charged antiferromagnetic domain walls coexisting with mobile carriers. We focus on the linear-in-$T$ resistivity $\rho(T) \approx \rho(0) + A T$. This unusual behavior has been observed to span orders of magnitude in temperature~\cite{Takagi1992,Bruin2013,Legros2019}. This  suggests that there is a  low-energy scatterer which drives this effect and hence the goal is to identify its origin which would be consistent with the persistence of the ``non-Fermi liquid'' behavior at lower temperatures. 

To build intuition, the paper starts with a variation of the old Bloch-Gr{\"u}neisen model~\cite{Bloch1930,Gruneisen1933} of linear-in-$T$ resistivity due to thermal phonons, but where the hopping scales exponentially with intersite distance. Phonon waves distort the lattice and at high enough temperature present a static background for electron hopping. Hence the theory of transport is well described by a random-hopping model with known statistics of hopping amplitudes scaling with temperature. It leads to linear resistivity across a wide range of temperature, but stops at the energy scale of the softest phonon. We reiterate the known fact that while this picture may be viable for describing anomalous transport in certain 2D materials, the energy scales are inconsistent with observations in the cuprates. The spin waves and hole-hole interactions are also readily ruled out as strange scatterers.

We then ask: is there another class of slow scatterer that can survive down to the lowest temperatures? We argue that the key ingredient is charged dopants that provide a random Coulomb potential~\cite{Galitski2008}, which is a source of glassy phases whose relaxation processes are the strange scatterers. Specifically, we consider destruction of the N\'eel long-range order upon doping via formation of antiferromagnetic domains separated by domain walls~\cite{Tranquada1995} (we focus on hole-doped compounds, but it works on the electron-doped side as well). We revisit the domain wall physics using both $tJ_z$ and $tJ$ models~\cite{Chernyshev2002}. We use exact diagonalization and DMRG methods to calculate the energy of a wall as a function of the density of interacting holes on it. It is shown that the wall becomes energetically favorable at a hole filling of about one third. In a doped antiferromagnet, the domain walls are charged and pinned by dopants.  Inside a domain, a nearest-neighbor hop displaces a spin and is effectively frozen out, while the diagonal hops  form the band, whose pockets are the pseudogap. These pseudogapped holes are argued to be the carriers that scatter off of the charged domain walls.

We then study the walls in the random potential of the dopants. We start with a classical model of parallel walls (stripes)~\cite{Tranquada1995,Tranquada1996,Hucker2011} and anneal it by Monte Carlo~\cite{Metropolis1953,Kirkpatrick1983} into a glass. The density of states of its low-energy hole moves is explicitly shown to be flat. We then requantize the holes and find that a part of these moves survives as two-level systems~\cite{AHV1972,Phillips1972}, whose density of states is flat as well. We repeat both steps for a model where the walls are free to form loops and find the same for a variety of models of Coulomb forces (bare Coulomb, Thomas-Fermi screened potential, and a Coulomb pseudopotential interpolating between the two). These low-energy moves are two-level systems, which are argued to be the strange scatterers.

\begin{figure}[t!]
\includegraphics[width=\columnwidth]{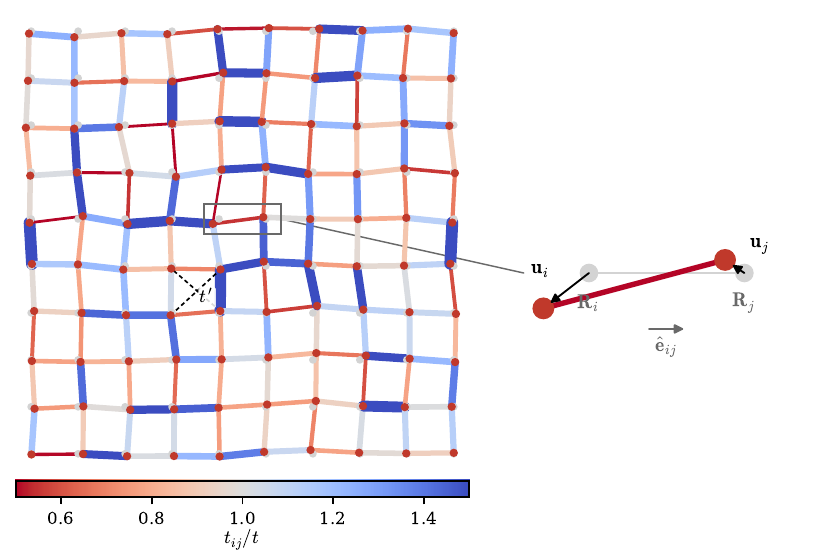}
\caption{A frozen snapshot of the breathing lattice: grey dots are the equilibrium positions $\mathbf R_i$, red dots the displaced ions. Bond width and color give the hopping $t_{ij}/t$, dashed lines the diagonal hoppings in one plaquette. Inset: one bond, with $\mathbf u_i$, $\mathbf u_j$ and $\hat{\mathbf e}_{ij}$.}
\label{fig:breathing}
\end{figure}

We then put together a phenomenological theory of transport~\cite{Black1979,Bashan2024,Tulipman2024}, where the itinerant holes scatter inelastically off of the two-level systems. This gives the linear-in-$T$ resistivity. The walls can also absorb and emit the itinerant holes (Kondo glass). We then calculate the specific heat, which is shown to be linear in temperature corrected by  marginal Fermi liquid logarithm~\cite{Varma1989}. Finally, we show that the interaction between the two-level systems, mediated by the itinerant holes, makes the Planckian coefficient universal.

\section{Electron transport in a classical ``breathing'' lattice}

To develop intuition, we start with a simple model of non-interacting fermions  hopping on a square lattice:
\begin{equation}
H_e = -t\sum_{ij,\sigma} e^{-\delta\ell_{ij}/\xi}\, c^\dagger_{i\sigma} c_{j\sigma} - \mu \sum_{i\sigma} n_{i\sigma},
\label{eq:He}
\end{equation}
where importantly the hopping, $t_{ij}\equiv t\,e^{-\delta\ell_{ij}/\xi}$, varies across the lattice and depends on the distance between the sites.
\begin{equation}
\begin{split}
\delta\ell_{ij} &= |\mathbf R_i+\mathbf u_i-\mathbf R_j-\mathbf u_j| - |\mathbf R_i-\mathbf R_j| \\
&= \hat{\mathbf e}_{ij}\cdot(\mathbf u_i-\mathbf u_j) + O(u^2),
\end{split}
\label{eq:dl}
\end{equation}
We allow bonds to stretch and contract relative to the perfect square lattice because of the phonon waves running through the crystal at a finite temperature. The lattice/phonon Hamiltonian is
\begin{equation}
H_{\rm ph} = \sum_i \frac{\mathbf p_i^2}{2M} + \frac{K}{2}\sum_{\langle ij\rangle} \big[(\mathbf u_i-\mathbf u_j)\cdot\hat{\mathbf e}_{ij}\big]^2
\label{eq:Hph}
\end{equation}
with $\mathbf R_i$ the equilibrium positions, $\mathbf u_i$ the displacements, $\delta\ell_{ij}$ the bond stretch, $\xi$ the decay length of the overlap, $K$ the spring constant of the nearest-neighbor bonds $\langle ij\rangle$, and $\hat{\mathbf e}_{ij}$ the unit vector along the equilibrium bond.

\begin{figure*}[t!]
\begin{minipage}[t]{0.48\textwidth}
\vspace{0pt}
\includegraphics[width=\linewidth]{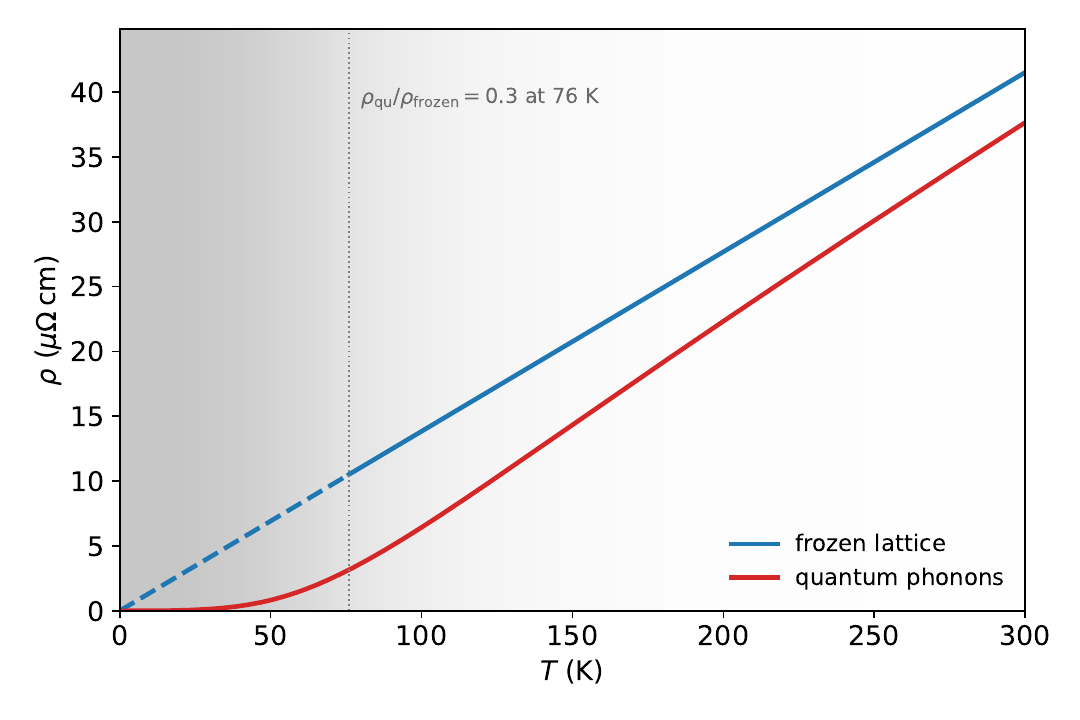}
\caption{Low-temperature resistivity of the breathing lattice: the blue line is the frozen-lattice result, Eq.~(\ref{eq:rho}), dashed where it no longer applies. The red curve replaces equipartition by the one-phonon Bose--Einstein weight (quantum phonons). The grey shade marks the deviation between the two, and the dotted line the conventional cutoff where the quantum curve has dropped to 30 percent of the frozen one. Parameters: $t=0.43$~eV, $\xi=a/7=0.54$~\AA, $K=7.3\times10^{4}$~dyn/cm, the Cu mass, $0.85$ electrons per site, and planes $6.6$~\AA\ apart for the conversion to $\mu\Omega\,$cm.}
\label{fig:rho_lowT}
\end{minipage}\hfill
\begin{minipage}[t]{0.48\textwidth}
\vspace{0pt}
\includegraphics[width=0.49\linewidth]{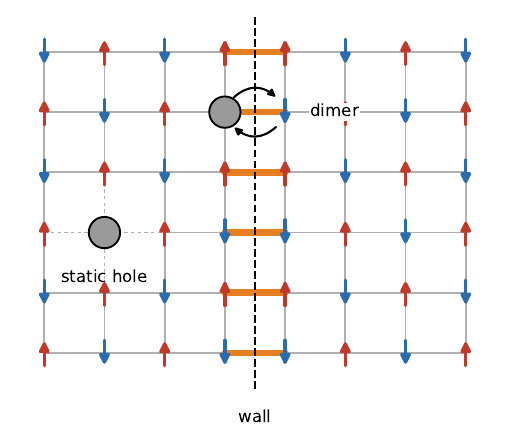}\hfill\includegraphics[width=0.49\linewidth]{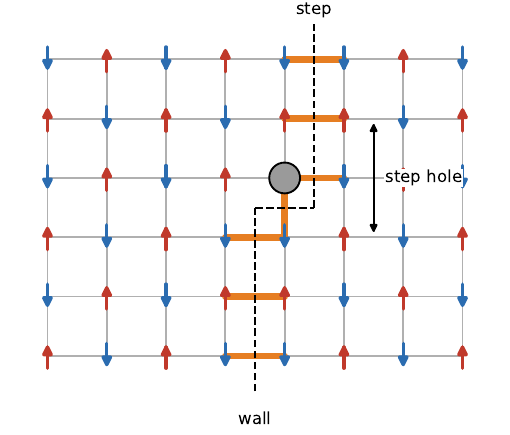}
\\ \makebox[0.49\linewidth]{(a)}\hfill\makebox[0.49\linewidth]{(b)}
\caption{One antiphase wall (dashed line) in the N\'eel state of Eq.~(\ref{eq:HtJz}). Red and blue arrows: spins up and down. Orange: the frustrated bonds, $J/2$ each. (a) Straight wall. Left circle: a static hole on a bulk site, its four removed bonds dotted, energy $2J$. Right circle and semicircle arrows: the dimer, the hole and the spin exchanging places across one frustrated bond, energy $\frac32J\pm t$. (b) Wall with a one-column step (kink), one extra frustrated bond. The step hole sits on the corner site and moves along the wall carrying the step with it (two-headed arrow), at no cost in exchange energy. Energies are counted from the state without the hole.}
\label{fig:walldimer}
\end{minipage}
\end{figure*}

At high-enough temperature, the lattice vibrations are much slower than electron hopping, and carriers effectively ``see'' a frozen snapshot of a breathing lattice as illustrated in Fig.~\ref{fig:breathing} (notice that we do not need to compare transport time scales across the entire sample, we just need the single electron hop to be much faster than the phonon timescales). In the classical regime, equipartition applies: the displacements $\mathbf u_{\mathbf q}$ are Gaussian with $\langle \mathbf u_{\mathbf q}\mathbf u_{\mathbf q}^\dagger\rangle = T\,D^{-1}(\mathbf q)$, where the force-constant matrix of Eq.~(\ref{eq:Hph}) is
\begin{equation}
D(\mathbf q)=2K\begin{pmatrix}1-\cos q_xa&0\\0&1-\cos q_ya\end{pmatrix}.
\label{eq:D}
\end{equation}
The stretch of a bond along $x$, $\delta\ell=u_x(\mathbf r+a\hat{\mathbf x})-u_x(\mathbf r)$, has variance
\begin{equation}
\langle\delta\ell^2\rangle=2T\!\int\!\frac{a^2\,d^2q}{(2\pi)^2}\,(1-\cos q_xa)\,\big[D^{-1}(\mathbf q)\big]_{xx}=\frac{T}{K}.
\label{eq:dl2}
\end{equation}
The integrand is constant, so stretches of different bonds are uncorrelated.

To first order $\delta t_{ij}=-t\,\delta\ell_{ij}/\xi$: a random-bond lattice with independent static Gaussian hoppings of variance $w_t^2 = t^2 T/(K\xi^2)\propto T$. For $w_t \ll t$ the linearized Boltzmann equation with the Born kernel is solved exactly (Appendix~\ref{app:phonons}). The sheet resistance per plane is
\begin{equation}
\begin{split}
\rho(T) &= \frac{h}{e^2}\,\frac{T}{4K\xi^2}\,\frac{1}{F(\varepsilon_F/t)},\\
F &= \frac{\mathcal E(\kappa)-(1-\kappa^2)\mathcal K(\kappa)}{\mathcal K(\kappa)+\mathcal E(\kappa)},
\qquad \kappa = \sqrt{1-\frac{\varepsilon_F^2}{16\,t^2}},
\end{split}
\label{eq:rho}
\end{equation}
with $\mathcal K$, $\mathcal E$ the complete elliptic integrals and $\varepsilon_F$ the Fermi energy.

The slope is set by the stiffness $K\xi^2$ alone, while $t$ and the carrier density enter only through $F$, which depends weakly on the filling. The choice of parameters is unimportant for this qualitative discussion but for concreteness we set the filling $0.85$ electrons per site, $\varepsilon_F \approx -0.30\,t$ and obtain 
\begin{equation}
\rho(T) \approx \frac{5}{4}\,\frac{h}{e^2}\,\frac{T}{K\xi^2},
\qquad
\frac{\hbar}{\tau_{\rm tr}} \approx 6.4\,\frac{t}{K\xi^2}\,T .
\label{eq:rhonum}
\end{equation}
The dimensionless coefficient of a linear scattering rate, $\hbar/\tau_{\rm tr}\equiv\alpha\,T$, is the ``Planckian'' coefficient \cite{Bruin2013,Legros2019}. Here $\alpha = 6.4\,t/(K\xi^2)$ is not universal but hovers of order one for a reasonable choice of parameters.

This linear-in-$T$ dependence breaks down at lower $T$, once $T$ falls below the phonon energies and equipartition fails: each mode then contributes with the ``quantum'' weight $z^2/\sinh^2 z$, $z=\hbar\omega_{\mathbf q}/2T$, the resistivity bends over near $T\sim\hbar\sqrt{K/M}/2\approx100$~K and falls as a power law ($T^3$ in this model) below, see Fig.~\ref{fig:rho_lowT}. The calculation is given in Appendix~\ref{app:phonons}.

We see that while phonons can give a linear-in-$T$ resistivity, the crossover temperature is too high to explain the data in the cuprates where the anomalous behavior was observed down to 20~mK~\cite{Mackenzie1996}.  We note however that this phonon mechanism potentially can  explain ``non-Fermi-liquid'' behavior in certain moir\'e systems where the phonons are much softer~\cite{WuHwangDasSarma2019,OchoaFernandes2023}.  For cuprates, we have to look for other sources of  scattering that would span orders of magnitude in temperature data. The qualitative lesson of this section though is that we need ``slow'' classical scatterers that survive at low energies if we want the strange metallicity to survive down to the corresponding low energies. This will eventually point us to glasses where the presence of flat density of states is an experimental fact~\cite{ZellerPohl1971}, albeit poorly understood. 

\section{Charged antiferromagnetic domain walls}
The next natural candidates are spin fluctuations in and close to the antiferromagnetic state. It is tempting to expand the previous discussion to scattering of holes off of the frozen background of fluctuating N\'eel order. However, the timescales here are reversed and it is not a reasonable approximation. The standard theory of hole-magnon scattering can be put together and gives a very high power, $\rho(T)\propto T^5$ (Appendix~\ref{app:magnons}).

Having excluded phonons and spin waves, we are back to square one searching for a low-energy scatterer that would explain a large window of strange metallicity from the sub-Kelvin temperatures.  Among the relevant energy scales there is nothing obvious at low energies. Electron-electron interactions do not provide linear-in-$T$ transport. Below we argue that one can however find a source of low-energy scattering by invoking antiferromagnetic domain walls. To reliably study them in the full quantum Hamiltonian is difficult, and we shall start with a simplified $tJ_z$ model to develop intuition. We shall restore a more accurate model wherever needed.

Here, consider the following model
\begin{equation}
\begin{split}
H_z={}&-\sum_{ij,\sigma}t_{ij}\,\hat P\,c^\dagger_{i\sigma}c_{j\sigma}\,\hat P-\mu\sum_i n_i\\
&+J\sum_{\langle ij\rangle}\left(S^z_iS^z_j-\frac{n_in_j}{4}\right) .
\end{split}
\label{eq:HtJz}
\end{equation}
Here $t_{ij}$ is the hopping, $\hat P$ removes double occupancy, $n_i=\sum_\sigma c^\dagger_{i\sigma}c_{i\sigma}$ is the electron number and $S^z_i$ the spin projection on site $i$, and $J$ is the exchange.
At half-filling it is just a 2D Ising model. The energy of the ground state per spin $E_0/N = - J$. Now consider a domain wall running through the $L\times L$ sample and separating two antiphase N\'eel domains.
The domain wall adds the energy $JL/2$, i.e. $J/2$ per frustrated bond, to the N\'eel ground state energy $E_0=-JL^2$.

Consider a single hole and the ``unphysical'' limit $t \ll J$ first. In this case, the hole can not hop between antiparallel spins to the leading order in $t/J$, and is either sitting on the ``correctly N\'eel-ordered'' sites or forms a dimer on the wall, see Fig.~\ref{fig:walldimer}. The energy of the latter configuration is lower than that of the former by $J/2+t$: the static hole costs $2J$ (four satisfied bonds removed), the dimer $\frac32 J - t$ (three satisfied bonds removed, the frustrated bond is free, and the hole hops across it).

The wall pays for itself once it holds enough holes. The energy of the wall with $N_h$ holes, relative to a sample  with the same holes in the bulk and no wall is
\begin{equation}
\Delta E=\frac{J}{2}L-N_h\left(\frac{J}{2}+t\right).
\label{eq:wallbalance}
\end{equation}
$\Delta E<0$ for a filling $\nu=N_h/L>\nu_c=J/(J+2t)$. At $t\ll J$, the wall forms only when nearly every frustrated bond holds a hole. 

\begin{figure}[t!]
\includegraphics[width=\columnwidth]{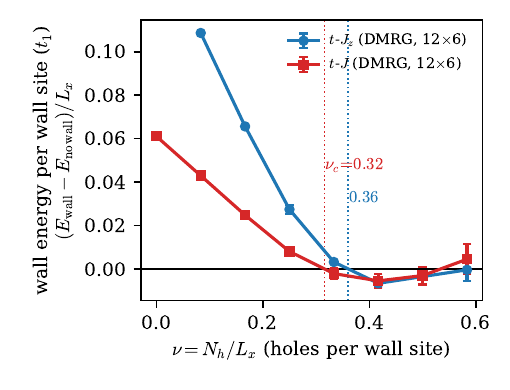}
\caption{Energy of an antiphase wall per wall site, $(E_{\rm wall} - E_{\rm no\,wall})/L_x$ in units of $t_1$, against its filling $\nu = N_h/L_x$, from DMRG on a $12 \times 6$ cluster ($L_x = 12$) with the N\'eel pattern frozen on its edges in phase (no wall) or in antiphase (one wall), at the $t_1$-$t_2$-$t_3$-$J$ parameters of LSCO, with $N_h = 0$ to $7$ holes: $t$-$J_z$ model (blue circles) and $t$-$J$ model (red squares). The lowest energy over the spin sectors and three starting states is extrapolated in the discarded weight. The wall pays for itself where the curve crosses zero: $\nu_c = 0.36$ ($t$-$J_z$) and $0.32$ ($t$-$J$), dotted lines.}
\label{fig:nuc}
\end{figure}

It is an intuitive but unphysical regime (even if we ignore the easy-axis simplification). The exchange coupling in real materials is $J \sim t^2/U < t$, where $U$ is the on-site repulsion.
For $t \gtrsim J$ the hole is dressed by the cloud of misaligned spins it creates by hopping: a polaron, whose energy lies below the energy $2J$ of a static hole. Eq.~(\ref{eq:wallbalance}) then becomes $\Delta E = JL/2 - N_h B$, where $B$ is the binding energy of one polaron to the wall, which in the relevant parameter regime can only be computed numerically. For $t_1 = 0.43$~eV, $t_2 = -0.17\,t_1$, $t_3 = 0.10\,t_1$~\cite{Pavarini2001,Markiewicz2005} and $J = 0.14$~eV~\cite{Coldea2001}, we diagonalize the one-hole problem exactly in a basis of hole-plus-string configurations, extrapolated in string length, and find $B = 0.56\,t_1$ on a straight wall and $0.66\,t_1$ at a step (Fig.~\ref{fig:walldimer}b). This leads to an estimate of the critical hole density $\nu_c \approx 0.25$ to $0.29$.

However, this exact diagonalization approach ignores hole-hole interactions. To account for those, we perform a DMRG study of up to seven holes on a $12 \times 6$ cluster with one wall at the same parameters, in both the $t$-$J_z$ and the $t$-$J$ model. Fig.~\ref{fig:nuc} shows the energy of the wall per wall site against its filling. In the $t$-$J_z$ model the wall energy changes sign between $\nu = 1/3$ and $5/12$ and in the $t$-$J$ model, Eq.~(\ref{eq:HtJ}) with the full Heisenberg exchange, between $\nu = 1/4$ and $1/3$. This is consistent with Ref.~\cite{Chernyshev2002}. This means that once  the hole linear density on the domain walls reaches the critical density $\nu_c$ (about 1/3), forming the walls  is energetically favorable.

\section{Doping the antiferromagnet}

Hence the picture emerges where we start with a N\'eel antiferromagnet at half-filling and upon doping, it becomes favorable to form antiferromagnetic domain walls with holes sitting on them.

\begin{figure}[t!]
\includegraphics[width=\columnwidth]{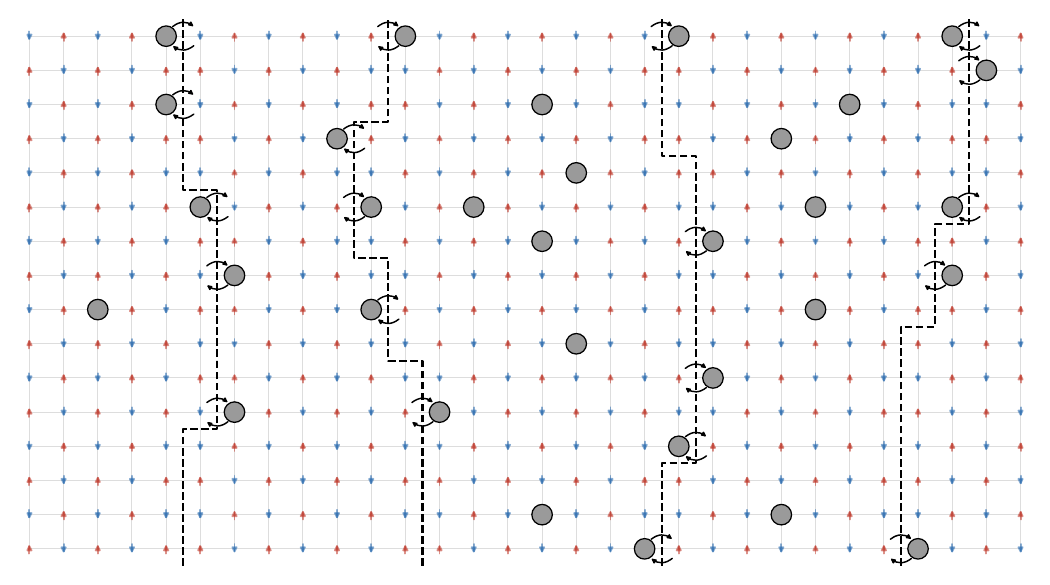}
\caption{A doped CuO$_2$ plane near the critical wall filling (schematic, Ising spins as in Fig.~\ref{fig:walldimer}). Dashed lines: antiphase walls with one-column kinks. Grey circles: holes, about $\nu_c$ per wall site on the walls and a smaller density of itinerant holes between them.}
\label{fig:dopedaf}
\end{figure}

As doping increases the holes first go to the walls (a wall that holds $\nu_c$ holes per site costs nothing). Hence increasing doping means more walls, spaced $d = \nu_c/x$ from each other. This  incommensurability proportional to $x$ is seen in neutron scattering~\cite{Yamada1998}. However, this cannot continue indefinitely. A wall is comprised of two columns of misaligned spins and it disturbs a column of spins on each side. On purely phenomenological grounds, once two walls are closer than four lattice constants they leave no antiferromagnet between them, and hence lose the meaning of a wall as there is no N\'eel order to disturb. The exchange energy that paid for the walls in the first place is no longer present. Therefore we conclude that there is a maximal packing of the walls about four lattice constants apart. This saturation is observed in experiment~\cite{Yamada1998}, where beyond $1/8$ doping (which is in the neighborhood of $\nu_c/4$ that the naive arguments provide) the walls are packed as densely as possible. Every further hole is therefore itinerant and moves between the walls (Fig.~\ref{fig:dopedaf}).

\begin{figure}[t!]
\includegraphics[width=0.75\columnwidth]{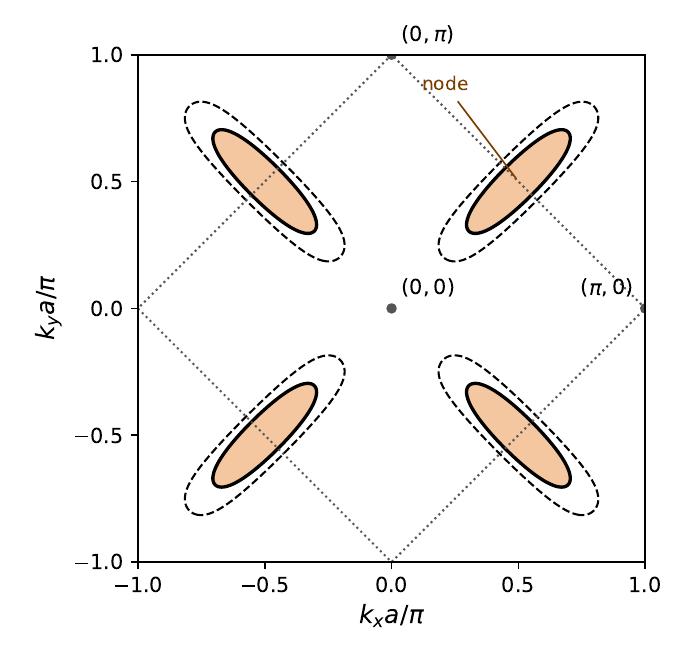}
\caption{Fermi surface of the itinerant holes at $x = 0.15$ when the nearest-neighbor hopping is blocked: the same-sublattice band $E_h(\mathbf k) = 4t_2\cos k_x a\cos k_y a + 2t_3(\cos 2k_x a + \cos 2k_y a)$ with $t_2 = -0.17\,t_1$, $t_3 = 0.10\,t_1$, $t_1 = 0.43$~eV. Shaded, solid: the four nodal pockets holding the $x - \nu_c/4 = 0.067$ itinerant holes per Cu ($\nu_c = 1/3$, walls four lattice constants apart). Dashed: the same band holding all $x$ holes, as the Luttinger count would require. A hole carries no free spin index in the N\'eel background (the sublattice fixes the removed spin), so the occupied area over the full zone is $(x-\nu_c/4)(2\pi/a)^2$. Dotted: boundary of the magnetic zone. The band at the antinode $(\pi,0)$ lies $1.44\,t_1 = 0.62$~eV from the Fermi level (bare value).}
\label{fig:fs}
\end{figure}

Hence we arrive at a relatively simple picture where we have two types of holes: $x - \nu_c/4$ itinerant ones moving around in the N\'eel background and $\nu_c/4$ propagating along the walls (we shall argue below that the key to resolving the linear-in-$T$ puzzle is to pin the latter by charged disorder, but we let them move for now). Only the former contribute to the canonical ARPES Fermi surface signal that measures the pseudogap. For an obvious reason, the ``Luttinger theorem'' is violated because some holes are ``eaten up'' by the walls. Equally straightforward is the antinodal pseudogap in this picture. The nearest-neighbor hopping, $t_1$, is blocked in the N\'eel background and only the same-sublattice hops, $t_2$ and $t_3$, survive. This is true even in the absence of long-range antiferromagnetic order, which is disrupted by the walls and/or thermal fluctuations. Putting everything together, the Fermi surface of the $t_2$-$t_3$-$J_z$ antiferromagnetic metal is as shown in Fig.~\ref{fig:fs}. We caution that the $t$-$J_z$ model is not a quantitative description of the material: in the $t$-$J$ model spin fluctuations dress the hole band and introduce coherence factors that redistribute spectral weight between the two sides of each pocket~\cite{Norman1998,Kanigel2006,Yang2006}, effects that are not included here and are beyond the scope of this section.

Instead, we now focus on transport properties of the itinerant holes in the low-temperature limit. The only sources of scattering are hole-hole interactions and scattering off the charged domain walls. The former is described by the standard theory and does not give the desired linear-in-$T$ behavior. The latter is a new ingredient. In the absence of additional disorder the holes on the walls are mobile and form a band. One can discuss interesting academic questions about the state they form on these one-dimensional strings, but it is clear that the only parameters in the clean case are the hopping amplitudes and the exchange coupling, $J_z$ or $J$. All of them are hundreds of kelvin in real materials, and hence the excitations of clean walls freeze out at low temperatures: they give a scattering rate that vanishes faster than linearly in $T$, not the linear law observed down to a few kelvin. The strange metal mystery remains.

\begin{figure*}[t!]
\includegraphics[width=\textwidth]{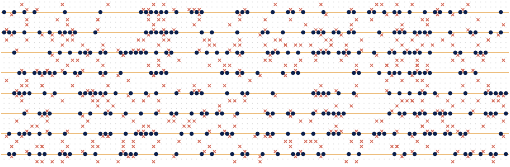}
\caption{Part of one annealed configuration of Eq.~(\ref{eq:Ecl}) with the pseudopotential~(\ref{eq:phipp}): eight of the 50 walls, 100 sites along each, for $L=200$, $x=0.15$ and $\kappa=30$. Lines: walls. Discs: holes. Crosses: Sr ions (those above and below the plane are drawn alike).}
\label{fig:wallstate}
\end{figure*}

\section{Pinning down the strange scatterer}

We now show that the charged domain walls may naturally provide the source of low-energy anomalous scattering, but to see it we need to add another ingredient hiding in plain sight - the dopant atoms randomly positioned below and above the copper-oxygen plane. They are the source of carriers that lead to strange metallicity and eventually superconductivity, but also the source of charge disorder~\cite{Galitski2008}. The dopants give rise to a random Coulomb potential that pins the holes sitting on the walls. As shown below, this leads to a glassy state of charged domain walls. The relaxation processes from the metastable state of this glass are argued to be the putative two-level-system-like scatterers. Apart from the localized holes on the walls, the remaining holes propagate in the short-range-ordered N\'eel background and scatter off of the glass, which as argued below, naturally leads to the linear-in-temperature resistivity across decades of temperature.

There are several difficulties, however, in putting together a quantitative theory of the domain wall glass in the cuprates. The first is related to the choice of a model. Different compounds are different in how the dopants act on the copper-oxygen planes. In LSCO each Sr ion is positioned about 1.8~\AA\ from the plane and donates one hole. In YBCO and the Bi compounds the holes come from oxygen farther away, in chains or separate layers, and their potential in the plane is smoother  and pins the walls collectively~\cite{LarkinOvchinnikov1979}. We will use the LSCO numbers for concreteness, but even within this family of compounds there are variations. In La$_{2-x}$Ba$_x$CuO$_4$ and La$_{1.6-x}$Nd$_{0.4}$Sr$_x$CuO$_4$ the oxygen atoms around each Cu tilt about a Cu-O bond. This makes the two bond directions in a plane inequivalent, and the walls line up along one of them forming stripes~\cite{Tranquada1995,Tranquada1996,Hucker2011}. In La$_{2-x}$Sr$_x$CuO$_4$ the tilt is about the diagonal, and both directions remain equivalent. We model the former as an array of parallel charged domain walls and the latter as unconstrained domains whose charged boundaries are allowed to form arbitrary loops. The second difficulty is the treatment of the charged walls/loops themselves. Their energy and preferred filling are known only from small clusters in select geometries (Fig.~\ref{fig:nuc}). The amplitude for a hole to hop along the wall, dressed by the spins and the lattice (spin polaron)~\cite{KaneLeeRead1989,MartinezHorsch1991,Mishchenko2004}, is not precisely known, and we keep it as a parameter. The third difficulty is related to the system size. A glass requires large lattices, where exact quantum calculations are out of reach.  We therefore split the problem into two: (i)~a classical calculation on large lattices to determine the density of hole and wall moves from a metastable glassy state after annealing (ii)~an exact diagonalization of a single hole move in a ``requantized glass'' after classical annealing to determine the tunneling amplitude and whether the move represents a TLS or an artifact of the classical treatment. 

\subsection{Classical charged stripe glass}

\begin{figure}[b!]
\centering
\includegraphics[width=0.8\columnwidth]{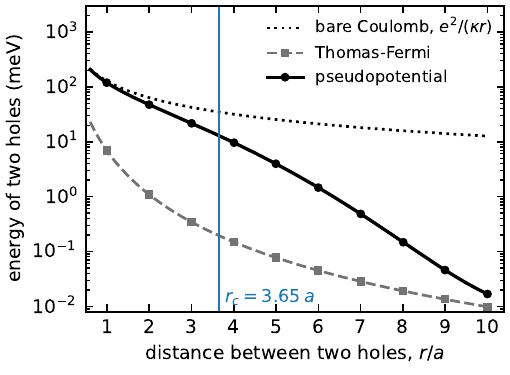}
\caption{Energy of two wall holes, $(e^2/\kappa)\,\phi(r)$, against their distance: bare Coulomb, Eq.~(\ref{eq:phi0}) (dotted), Thomas-Fermi, Eq.~(\ref{eq:phiscr}) (dashed), and the pseudopotential, Eq.~(\ref{eq:phipp}) (solid). Here $\kappa=30$ and the vertical line marks $r_c$.}
\label{fig:coulomb}
\end{figure}

\begin{figure*}[t!]
\includegraphics[width=\textwidth]{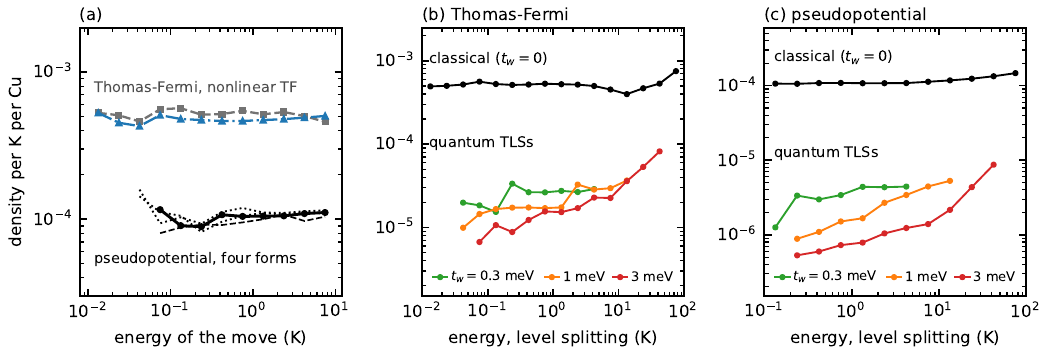}
\caption{Stripe glass of Eq.~(\ref{eq:Ecl}), densities per unit energy per Cu site. (a) Density of one-hole moves against the energy of the move for six choices of Coulomb: Thomas-Fermi, Eq.~(\ref{eq:phiscr}) (squares), nonlinear Thomas-Fermi pair energies (triangles), and four forms of the pseudopotential, Eq.~(\ref{eq:phipp}): $r_c=3.65\,a$ (circles), $r_c=2.58\,a$ and $4.71\,a$ (dotted), and the sharper weight $w=e^{-(d/r_c)^4}$ (dashed). Here $L=200$, $x=0.15$, $\kappa=30$, 128 realizations of the Sr positions each. (b) Thomas-Fermi: density of one-hole moves against the energy of the move (black, $t_w=0$): $L=200$, $x=0.15$, $\kappa=30$, 1024 realizations of the Sr positions ($4\times10^7$ Cu sites), cooled as in (c). Green, orange, red: density of the quantum two-level systems of $H_w$, Eq.~(\ref{eq:Hw}), against the splitting of the two lowest levels of each hole, for $t_w=0.3$, 1, and 3~meV. (c) The same for the pseudopotential, Eq.~(\ref{eq:phipp}): $L=200$, $x=0.15$, $\kappa=30$, 1024 realizations of the Sr positions. In (b) and (c) the quantum curves are shown below $2t_w$.}
\label{fig:dosstraight}
\end{figure*}

We start  with classical energetics of straight charged domain walls in the background of the randomly positioned dopant atoms.  The energy of a configuration is the following
\begin{equation}
\begin{split}
E_{cl} = {}& \frac{e^2}{\kappa}\Big[\frac12\sum_{i\neq j} h_i h_j\,\phi_{ij} - \sum_{i,l} h_i\,\phi_{il}\Big] \\
&+ \sum_w \frac{\lambda}{2L}\,(N_w-\nu_0 L)^2 .
\end{split}
\label{eq:Ecl}
\end{equation}
where $h_i=0,1$ is the number of holes on wall site $i$, $l$ labels the Sr ions, $N_w=\sum_{i\in w}h_i$ is the number of holes on wall $w$ of length $L$, $\nu_0$ is the optimal filling of a wall, and $\lambda$ is the corresponding stiffness. We take the latter two from the DMRG calculation of a single wall: near its minimum the wall energy per site of Fig.~\ref{fig:nuc} is $f(\nu)\approx f_0+\frac{\lambda}{2}(\nu-\nu_0)^2$, and the three $t$-$J$ points closest to the minimum give $\nu_0=0.42$ and $\lambda=0.37$~eV. The potentials $\phi_{ij}$ and $\phi_{il}$ are the Coulomb potentials between two wall sites and between a wall site and a Sr ion. The choice of Coulomb is not entirely trivial because of screening by the itinerant holes and the complex dielectric function of the base insulating material. The naive choices are (1)~the bare Coulomb
\begin{equation}
\phi_{0}(q,z)=\frac{2\pi\,e^{-q|z|}}{q},
\label{eq:phi0}
\end{equation}
and (2)~its Thomas-Fermi screened version
\begin{equation}
\phi_{\rm TF}(q,z)=\frac{2\pi\,e^{-q|z|}}{q+q_s},\qquad q_s=\frac{2\pi e^2N_F}{\kappa a^2},
\label{eq:phiscr}
\end{equation}
where $q$ is the in-plane wave vector, $z=0$ for $\phi_{ij}$ and $z=1.84$~\AA\ for $\phi_{il}$, $N_F$ is the density of states of the itinerant holes and $\kappa$ is the dielectric constant. The experimental measurements of the long-wavelength dielectric constant in LSCO report a wide range of values, but it is generally large~\cite{Reagor1989,Chen1991} and we shall adopt the value of 30 (no qualitative details or conclusions depend on this choice). Clearly, neither choice is exact and further improvements are possible, for example by invoking the exact Stern-like polarizability~\cite{Stern1967}. We have explicitly verified using six different choices of Coulomb [Fig.~\ref{fig:dosstraight}(a)] that the glass we discuss below is remarkably stable under any changes of the Coulomb potential and so are its main properties, crucially a flat density of states of two-level systems (only its overall magnitude depends on the choice). A more quantitative theory would need to incorporate first-principles values of the self-consistent screened Coulomb pseudopotential, which resolve lattice lengthscales. The purpose of this work is not that, but to point out the underlying universal structure of strange scattering so we do not attempt first-principles analysis here, but all things being equal we found the following Coulomb pseudopotential to be the most reasonable choice on physical grounds
\begin{equation}
\phi=w\,\phi_{0}+(1-w)\,\phi_{\rm TF},\qquad w=e^{-d^2/r_c^2},
\label{eq:phipp}
\end{equation}
where $\phi_0(r,z)=1/d$ and $\phi_{\rm TF}(r,z)$ are Eqs.~(\ref{eq:phi0}) and (\ref{eq:phiscr}) in real space, $d=\sqrt{r^2+z^2}$ is the distance between the two charges, and $r_c=3.65\,a$ is the mean distance between the itinerant holes. It interpolates smoothly between the  bare Coulomb at a few-lattice-constant scales and the long-range screened Thomas-Fermi form (Fig.~\ref{fig:coulomb}). We reiterate that the key findings are largely unaffected by this choice.

We consider a system of $L\times L$ copper sites ($L=200$) with periodic boundary conditions in both directions and $L/4$ parallel domain walls of $L$ sites each, four lattice constants apart. The $xL^2$ Sr ions are placed at random among the $2L^2$ plaquette centers, $1.84$~\AA\ above and below the plane. Each wall initially holds $\nu_0L$ holes at random sites. The remaining holes are itinerant and enter only through the screening in Eqs.~(\ref{eq:phiscr}) and (\ref{eq:phipp}). To find the metastable configurations of the wall holes, we use simulated annealing~\cite{Kirkpatrick1983} with the Metropolis acceptance rule~\cite{Metropolis1953}: the system is evolved by random moves at an annealing temperature $T_{\rm MC}$, which is slowly lowered until the configuration freezes. A randomly chosen hole attempts a move, which is accepted with the probability $\min\left(1,e^{-\Delta E/T_{\rm MC}}\right)$, where $\Delta E$ is the corresponding change of the energy~(\ref{eq:Ecl}). The allowed moves are hops by one, two, or three sites along the wall in either direction and hops to either of the two neighboring walls with a shift of up to three sites along it. One sweep corresponds to one attempted move per hole. The temperature $T_{\rm MC}$ is lowered geometrically from $0.33$~eV to $10^{-4}$~eV over $2.6\times10^4$ sweeps. After the anneal, the configuration is quenched to zero temperature: we go through the holes one by one, and each hole takes the first of its allowed moves that lowers the energy. This is repeated until no hole has an energy-lowering move left. 

The resulting configuration is a local minimum of Eq.~(\ref{eq:Ecl}) with respect to the allowed moves. Note that it is one of many such minima and is not the ground state, finding which is likely an NP-hard problem~\cite{Barahona1982} (and it is not physical anyway, because nature does not compute the absolute glassy minimum either). In what follows, we use $x=0.15$ (50 walls, 6000 Sr ions, and 4200 holes on the walls) and repeat the procedure for 1024 independent realizations of the Sr positions.

While there are no zero-energy hole moves by construction in the annealed configuration, we expect, per glass phenomenology, and verify it numerically that there are moves with arbitrarily small energy (at the large system size). For $L=200$, we find the infrared cutoff of the glassy moves (the lowest move of a typical realization) to be about $0.03$~K for Thomas-Fermi and $0.2$~K for the pseudopotential, with the rare moves across the $1024$ realizations as low as $10^{-4}$~K. We calculate the density of wall moves numerically and plot the resulting histogram  in Fig.~\ref{fig:dosstraight}(b) (Thomas-Fermi) and (c) (pseudopotential) (black curve), which shows  density of moves per unit energy per Cu site.

We see a remarkable flatness of the density of states (DoS) which spans across three orders of magnitude in energy (expressed here in temperature units). The low-temperature cut-off is most certainly the artifact of the finite system size, and we can push the flat DoS to as low a temperature as desired by scaling up $L$. While the details of the model are very specific, the results are not and are expected to be universal across a large family of charged domain wall glasses. 

\subsection{Quantum two-level systems in the stripe glass}

It is tempting to take the flat density of states of the classical calculation in the previous section and build a theory of transport based on that similar to Ref.~\cite{Tulipman2024}, which would immediately yield a linear-in-$T$ scattering rate. This however would be incorrect because close-in-energy classical configurations can be parts of the same quantum state. For example, a classical description would treat the two positions of the hole in the dimer of Fig.~\ref{fig:walldimer}a as different states, while they form a single bonding state of the hole hopping between them, with the antibonding state $2t$ above.

\begin{figure}[t!]
\includegraphics[width=\columnwidth]{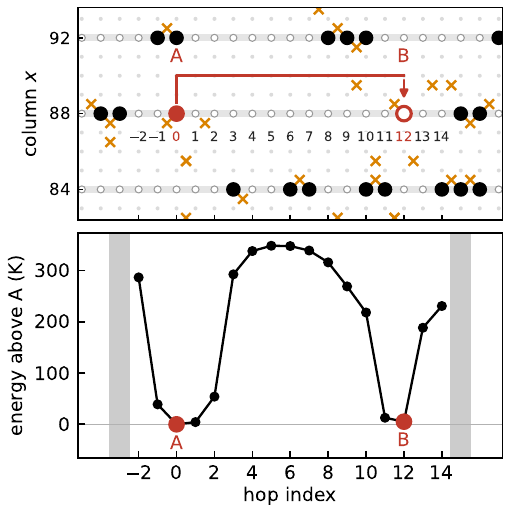}
\caption{One wall hole moved along its wall from a classical minimum A to a second minimum B of its energy along the wall, 12 sites away, with all other holes fixed. Top: the wall of the hole and the two neighboring walls. Black circles: holes. Crosses: Sr ions. Red: the hole in A (filled) and its site in B (open). Numbers: hop index along the path. Bottom: classical energy of the hole against the hop index. Gray bands: the neighboring holes on the same wall.}
\label{fig:qtls}
\end{figure}

What we do to separate the wheat from the chaff is we diagonalize exactly the one-hole problem of every wall hole in the annealed configurations. That is, each wall hole is allowed to hop between its two neighboring holes, which are kept fixed:
\begin{equation}
H_w=\sum_i V_i\,\ket{i}\bra{i}-t_w\sum_i\big(\ket{i}\bra{i+1}+{\rm h.c.}\big),
\label{eq:Hw}
\end{equation}
where $\ket{i}$ is the state with the hole on wall site $i$, $V_i$ its classical energy~(\ref{eq:Ecl}), and $t_w$ the hopping amplitude along the wall. The two lowest levels of each hole form a two-level system. The hopping $t_w$ is suppressed from the native hopping amplitude by the polaronic effects. A hole on the wall displaces the neighboring ions, and this lattice distortion has to move with the hole at every hop. We treat it as a parameter, varying it from $t_w=0$ (which reproduces the classical moves along the wall exactly) to $t_w=70$~meV. Keeping the neighboring holes fixed is justified for $t_w\lesssim1$~meV.

The higher the hopping, the more of classical low-energy moves are ``melted away.'' Figure~\ref{fig:qtls} shows an example of a surviving quantum TLS (defined as the two lowest levels of a wall hole that are split by less than $2t_w$ and associated with two different wells). The top panel shows the move from a classical metastable minimum to another close in energy state, and the bottom panel the energy of the hole along the wall, with two sites beyond the initial and final positions.

The colored curves in Fig.~\ref{fig:dosstraight}(b,c) show the density of states of quantum two-level systems (the two lowest levels of each hole in Eq.~(\ref{eq:Hw})) associated with the single-hole hops on the $200\times200$ system. We see that while the classical TLS counts get strongly suppressed, the quantum TLS DoS remains approximately flat below the edge at $2t_w$. We should point out that this DoS is a severe undercount, because moves involving larger number of holes and wall rearrangements are not included. We have examined the former and found that two- and three-hole TLSs are at least as numerous as the one-hole ones, but going to larger groups of holes is computationally challenging. The true density of TLS is a difficult problem, but their existence appears robust.

\subsection{Classical charged loop glass}

The stripe model studied above is promising and largely gives us ``what we want'': a flat density of quantum TLS, which in turn gives rise to linear-in-$T$ resistivity. But it is fairly specific and is of relevance only to a narrow subclass of lanthanum-based cuprates, La$_{2-x}$Ba$_x$CuO$_4$ and La$_{1.6-x}$Nd$_{0.4}$Sr$_x$CuO$_4$, which show such stripes~\cite{Tranquada1995,Tranquada1996,Hucker2011}. One can wonder whether the results are artifacts of this particular model or are more generic.

We argue for the latter. In fact, the universality of glass physics across a variety of seemingly unrelated systems is a known experimental fact~\cite{ZellerPohl1971,Pohl2002}. The nature of this universality is a major open problem in and of itself~\cite{LeggettVural2013}. We do not attempt a full resolution of this puzzle here, but provide another concrete example of a charged domain wall glass that shows similar TLS physics~\cite{AHV1972,Phillips1972} and is of relevance to a wider class of cuprate high-temperature superconductors, such as La$_{2-x}$Sr$_x$CuO$_4$, where no static stripe order is observed and the walls have no preferred direction~\cite{Yamada1998,Kivelson2003}.

The model we study does not dictate the geometry of domain wall boundaries, which may snake around, close into loops, shrink and disappear altogether (potentially resulting in a fermionic or bosonic~\cite{Mitchell2012} charge-only Coulomb glass similar to that by Efros and Shklovskii~\cite{EfrosShklovskii1975,Baranovskii1980} that we do not study here). The morphology of the walls is decided by the energetics of the model, which we choose as follows
\begin{equation}
\begin{split}
E_{\rm loop}={}&\frac{e^2}{\kappa}\Big[\frac12\sum_{i\neq j}h_ih_j\,\phi_{ij}-\sum_{i,l}h_i\,\phi_{il}\Big]\\
&{+\sum_w\frac{\lambda}{2P_w}\,(N_w-\nu_0P_w)^2.}
\end{split}
\label{eq:Eloop}
\end{equation}
The first two terms and the meaning of  $\nu_0$ and $\lambda$ are the same as in Eq.~(\ref{eq:Ecl}). All sites without a localized hole  host Ising spins, and the localized holes, $N_h=xL^2/2$, always stay on the walls. The last term is a phenomenological crowding term which we extend from Eq.~(\ref{eq:Ecl}) to walls of an arbitrary length.  We sum over all distinct walls and the last term assigns the energy to $N_w$ holes  on the wall, $w$, with perimeter, $P_w$ (i.e., the number of its sites including both frustrated bonds and holes). A wall is the boundary between two neighboring N\'eel domains of the Ising spins, and each closed line is a separate wall. A hole shared by $k$ walls counts $1/k$ on each. There is no separate exchange term: the last term includes the cost of an empty wall, $\lambda\nu_0^2/2\approx33$~meV per unit length. We have tried a number of other models, including those based on more microscopic input into the classical energy (informed by the DMRG calculations of specific loop configurations) and local definition of the crowding energy. They are much more cumbersome, but give qualitatively similar results (annealing into a glass, flat density of states of classical moves, the presence of low-energy two-level systems). Hence, we chose  the simplest reasonable model  (\ref{eq:Eloop}) which is a representative charged loop glass, but recognize that the specific numbers for the density of states of the hole moves and two-level systems have to be taken with a grain of salt. 

\begin{figure}[t]
\includegraphics[width=\columnwidth]{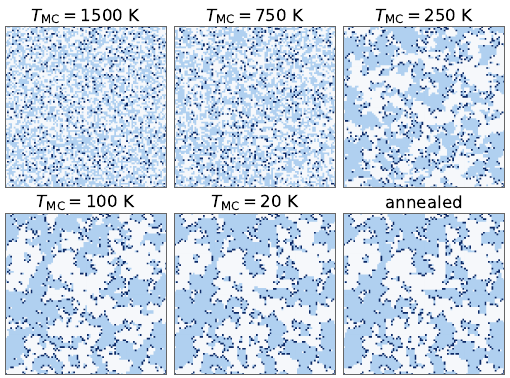}
\caption{One cooling run of the loop model, Eq.~(\ref{eq:Eloop}), with the pseudopotential, Eq.~(\ref{eq:phipp}): a window of $95\times95$ sites of a $200\times200$ sample at $x=0.15$, at five temperatures $T_{\rm MC}$ of the cooling from 0.30~eV in 21896 sweeps, and the annealed state after the final quench. White and blue: the two N\'eel patterns. Dark: localized holes.}
\label{fig:loopannealpp}
\end{figure}

First we simulate a $200 \times 200$ lattice at the 15\% doping, and randomly positioned strontium atoms above or below the plane as before, with the pseudopotential~(\ref{eq:phipp}). We again perform annealing by Metropolis Monte Carlo from 0.30~eV (3500~K)  down to 1.2 K in $2.2\times10^4$ sweeps. An update flips one spin, or two neighboring spins, or moves a localized hole. After the last sweep we quench: every change of one or  two neighboring spins or move of a localized hole that lowers the energy is applied, until none is left. We repeat this for 128 realizations of the Sr positions to collect statistics. Figure~\ref{fig:loopannealpp} shows an example of a cooling run. We observe the formation of glassy domains between 750 and 250~K.

\begin{figure}[t]
\includegraphics[width=\columnwidth]{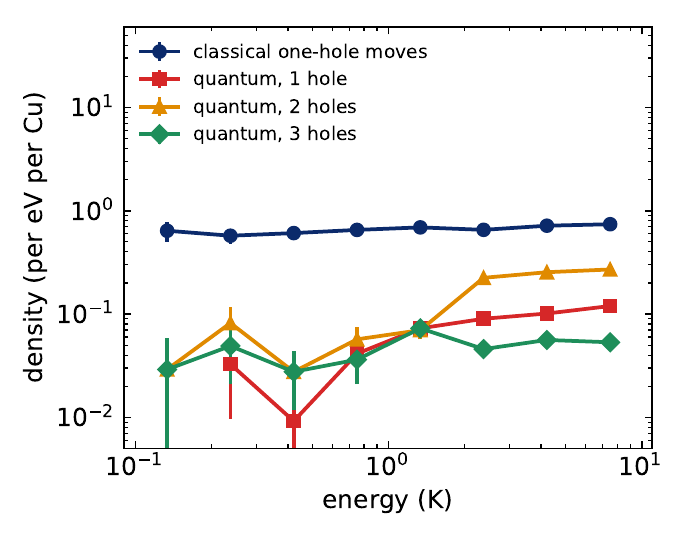}
\caption{Loop glass of Eq.~(\ref{eq:Eloop}) with the pseudopotential, Eq.~(\ref{eq:phipp}), $200\times200$ sites, 128 realizations of the Sr positions: density against energy of the classical one-hole moves (circles) and of the quantum two-level systems of one, two, and three holes at a hop of 1~meV (squares, triangles, diamonds). Here the holes hop between the sites of their classical moves with the spins fixed, and a system is counted when each of its holes moves by more than one half of a charge between the two localized combinations of the two lowest states. The states are quenched further, until no move of two or three holes lowers the energy. The three-hole curve is a lower bound.}
\label{fig:loopdos}
\end{figure}

As before, we then examine the statistics of classical hole moves and plot the corresponding density of states in Fig.~\ref{fig:loopdos}. Again we observe a remarkable and persistent flatness which is present across a broad range of models, parameters, and system sizes. These examples can be of interest to the glass physics as is, because they provide a large class of concrete models which support the experimentally observed universality in the density of low-energy excitations of glasses and the corresponding linear-in-$T$ heat capacity discussed below. But our focus is a quantum glass which will provide a  background for the itinerant hole to scatter off into a strange metal.

\subsection{Quantum charged loop glass. Two-level systems.}

We now requantize the holes and explore the energy landscape of each classical hole move in the frozen ``Hartree'' potential of the other holes. We are interested in extracting two-level systems as opposed to classical artifacts, which in the presence of hopping hybridize into bonding and antibonding states. We define a TLS as the two lowest levels of a hole hopping in this frozen potential, with amplitude $t_w$ to the nearest neighbors and $-0.17\,t_w$, $0.10\,t_w$ to the second and third ones, between which the hole's charge moves by more than one half. A nearest-neighbor hop displaces a spin, so the states are indexed by the positions of both the hole and the spins around it. Their splitting is $E=\sqrt{\epsilon^2+d_0^2}$, where $\epsilon$ is the energy bias of the two states and $d_0$ the tunnel splitting. A move between nearest-neighbor sites has $d_0=2t_w$: it becomes a bonding-antibonding pair with $E\geq 2t_w$ and drops out of the low-energy count. What survives are moves between more distant sites, where the tunnel splitting is small.

Figure~\ref{fig:loopdos} shows the density of states of TLS as a function of their energy. It is several times smaller than that of the classical moves. Below 1~K the events are too few to show a trend. Larger systems resolve lower energies, and we expect that in the thermodynamic limit the flatness remains down to zero temperature. We reiterate that whatever class of moves we study they would only contribute to a part of the total TLS count. There always exist more complex moves from  a combination of lower-energy simpler moves. E.g., Fig.~\ref{fig:loopdos} shows TLS associated with two-hole and three-hole moves in the charged loop glass (triangles and diamonds), next to the one-hole TLS (squares). Just like in the stripe glass case, we observe no decrease in their density of states. Furthermore, apart from the charge moves, we have also observed a flat density of wall rearrangements and spin moves in more complex models. The latter are especially numerous in our model (one to two orders of magnitude larger than charged TLSs), but could be an artifact of it and hence are not shown. All in all, there appears to be an abundance of TLS of various kinds in a variety of glasses, which as argued below is all we need to explain the universality.
 
 \begin{figure}[t]
\includegraphics[width=\columnwidth]{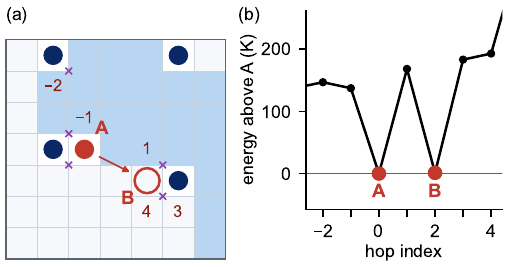}
\caption{One localized hole of the loop glass moved between two classical minima, A and B, with all other holes fixed, on $200\times200$ sites with Thomas-Fermi, Eq.~(\ref{eq:phiscr}). (a) The move (arrow). Colors as in Fig.~\ref{fig:loopannealpp}, crosses: Sr ions, numbers: hop index. (b) Classical energy along the two hops from A to B and two further hops at each end. B lies 1.2~K above A, behind a barrier of 14.5~meV.}
\label{fig:looptls}
\end{figure}
 
At the microscopic level, whether a particular TLS is ``activated'' depends on the measurement used to probe it. In transport, a class of TLS matters only if the itinerant holes scatter off it.
To describe the TLS we use the standard tunneling model of Anderson, Halperin, and Varma~\cite{AHV1972} and Phillips~\cite{Phillips1972}:
\begin{equation}
H_{\rm TLS}=\frac{\epsilon}{2}\underbrace{\big(\ket{B}\bra{B}-\ket{A}\bra{A}\big)}_{\hat\tau^z}-\frac{d_0}{2}\underbrace{\big(\ket{A}\bra{B}+\ket{B}\bra{A}\big)}_{\hat\tau^x},
\label{eq:HTLS}
\end{equation}
where $\ket{A}$ and $\ket{B}$ are the two classical positions of the hole (see e.g., Fig.~\ref{fig:looptls}, which shows an example of a TLS taken from our simulations). Its eigenvalues are $\pm E/2=\pm\frac12\sqrt{\epsilon^2+d_0^2}$.

\section{Strange Transport}

\begin{figure}[t]
\includegraphics[width=\columnwidth]{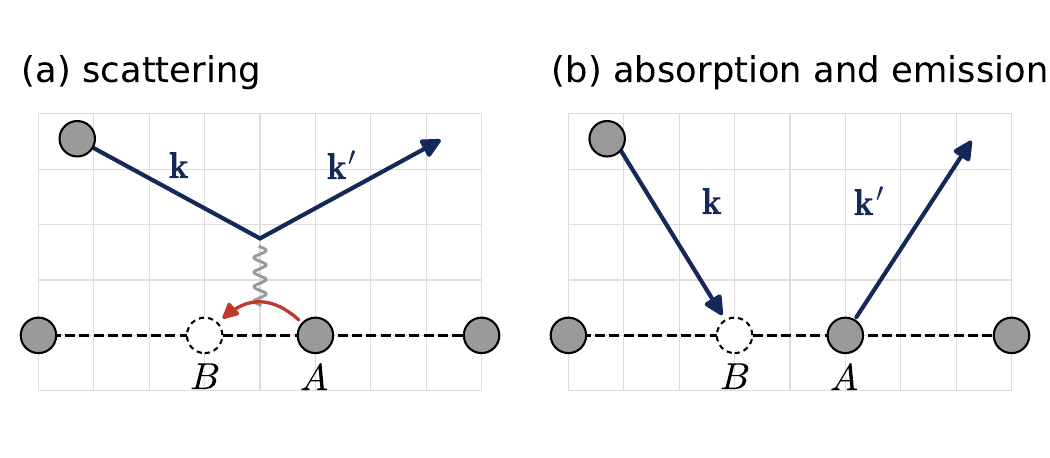}
\caption{Two processes that take a two-level system from $A$ to $B$. (a) An itinerant hole scatters from $\mathbf k$ to $\mathbf k'$. (b) An itinerant hole $\mathbf k$ is absorbed at $B$, and the hole of $A$ is emitted as $\mathbf k'$. Dashed line: wall. Discs: holes.}
\label{fig:processes}
\end{figure}

We now proceed with a more or less standard theory of transport~\cite{Black1979,Bashan2024,Tulipman2024} in the presence of the charged wall glass. The key idea again is that holes split into two groups: localized holes on the walls that give rise to two-level systems and pseudogapped itinerant holes that are the carriers scattering off of them. Of course, both types  come from the same electrons, which gives rise to emission and absorption processes in addition to the conventional scattering. The two inelastic processes that contribute to ``strange transport'' are shown in Figure~\ref{fig:processes}.

The simplest Hamiltonian that describes hole-TLS scattering is the following:
\begin{equation}
\begin{split}
\hat H={}&\sum_{\mathbf k}\xi_{\mathbf k}\,\hat c^\dagger_{\mathbf k}\hat c_{\mathbf k}+\sum_s\Big[\frac{\epsilon_s}{2}\,\hat\tau^z_s-\frac{d_{0s}}{2}\,\hat\tau^x_s\Big]+\hat H_{\rm dis}\\
&+\frac1N\sum_{s\mathbf k\mathbf k'}\Big[u_{As}\ket{A}\bra{A}_s+u_{Bs}\ket{B}\bra{B}_s\Big]\hat c^\dagger_{\mathbf k'}\hat c_{\mathbf k},
\end{split}
\label{eq:Htr}
\end{equation}
where $\hat c_{\mathbf k}$ are the itinerant holes with energies $\xi_{\mathbf k}$ from the chemical potential, $\hat\tau^{x,z}_s$ those of Eq.~(\ref{eq:HTLS}) for the TLS $s$, $u_{As}$, $u_{Bs}$ the matrix elements between $\mathbf k$ and $\mathbf k'$ of the potential a hole feels with the TLS in $A$ or $B$, $N$ the number of Cu sites, and $\hat H_{\rm dis}$ the static disorder due to the strontium dopants.

We then use Fermi's golden rule for the out-scattering rate (the rate at which a carrier in state ${\mathbf k}$ leaves it by flipping a two-level system).
\begin{equation}
\begin{split}
\frac{\hbar}{\tau_{\rm out}(\xi_{\mathbf k})}=\frac{2\pi N_F}{N}\sum_s g_s^2\Big\{&p_-\big[1-f(\xi_{\mathbf k}-E_s)\big]\\
&+p_+\big[1-f(\xi_{\mathbf k}+E_s)\big]\Big\},
\end{split}
\label{eq:tauout}
\end{equation}
and the reverse in-scattering rate
\begin{equation}
\frac{\hbar}{\tau_{\rm in}(\xi_{\mathbf k})}=\frac{2\pi N_F}{N}\sum_s g_s^2\Big\{p_-\,f(\xi_{\mathbf k}+E_s)+p_+\,f(\xi_{\mathbf k}-E_s)\Big\}.
\label{eq:tauin}
\end{equation}
Here $g_s^2=(d_{0s}/2E_s)^2\,\langle|u_{Bs}(\mathbf k',\mathbf k)-u_{As}(\mathbf k',\mathbf k)|^2\rangle_{\rm FS}$ is the squared matrix element for flipping the TLS averaged over the Fermi surface and $p_\pm=e^{\mp E_s/2T}/[2\cosh(E_s/2T)]$ is the thermal probability that the TLS is in the excited/ground state, which are split by $E_s=\sqrt{\epsilon_s^2+d_{0s}^2}$, and $f(\xi)=1/(e^{\xi/T}+1)$ is the Fermi function.
The inelastic scattering rate is the sum of the two

\begin{equation}
\frac{\hbar}{\tau(\xi_{\mathbf k})}=\frac{2\pi N_F}{N}\sum_s g_s^2\,\frac{1+\cosh(\xi_{\mathbf k}/T)}{\cosh(\xi_{\mathbf k}/T)+\cosh(E_s/T)}.
\label{eq:tauinel}
\end{equation}

For a microscopic calculation in a glass, we strictly speaking need to calculate the individual coupling constant to each TLS and sum over them. However, if we assume that the coupling $g^2(E_s)$ is weakly splitting dependent and replace it with an average $\bar{g}^2$, we can replace the sum with the integral weighted by the TLS' density of states  per Cu site, $n(E)$:

\begin{equation}
\frac{\hbar}{\tau(\xi_{\mathbf k})}=2\pi N_F\,\bar g^2\int_0^\infty dE\,n(E)\,\frac{1+\cosh(\xi_{\mathbf k}/T)}{\cosh(\xi_{\mathbf k}/T)+\cosh(E/T)}.
\label{eq:tauint}
\end{equation}
For the flat density of states of the glass, $n(E)=n_0$, this gives
\begin{equation}
\frac{\hbar}{\tau(\xi_{\mathbf k})}=2\pi N_F\,n_0\,\bar g^2\,\xi_{\mathbf k}\coth\frac{\xi_{\mathbf k}}{2T}.
\label{eq:taulin}
\end{equation}

For isotropic scattering, the conductivity  reads
\begin{equation}
\sigma=\frac{e^2N_F}{a^2}\,\langle v_x^2\rangle _{\rm FS} \int d\xi\,\Big(-\frac{\partial f}{\partial\xi}\Big)\frac{1}{1/\tau_0+1/\tau(\xi)},
\label{eq:sigma}
\end{equation}
where  $\tau_0$ is the scattering time due to the static disorder. For $1/\tau\ll1/\tau_0$ the rates add:
\begin{equation}
\frac{\hbar}{\tau_{\rm tr}}=\frac{\hbar}{\tau_0}+\alpha\,T,\qquad\alpha=\frac{\pi^3}{2}\,N_F\,n_0\,\bar g^2 .
\label{eq:alphaTLS}
\end{equation}
The ``Planckian coefficient'' $\alpha$~\cite{Bruin2013,Legros2019} here is a dimensionless number that depends on the density of TLS and the average coupling.

The walls can also absorb and emit the itinerant holes [Fig.~\ref{fig:processes}(b)]. This adds to Eq.~(\ref{eq:Htr}) the hop between the wall and the band,
\begin{equation}
\hat H_t=\frac{1}{\sqrt N}\sum_{s\mathbf k}\Big[t_{As}\,\hat d^\dagger_{As}\hat c_{\mathbf k\sigma_{As}}+t_{Bs}\,\hat d^\dagger_{Bs}\hat c_{\mathbf k\sigma_{Bs}}+{\rm h.c.}\Big],
\label{eq:Ht}
\end{equation}
where $\hat d_{As}$ and $\hat d_{Bs}$ are  annihilation operators for the $s$-th TLS in positions $A$ and $B$, and $t_{As}$, $t_{Bs}$ are the hopping amplitudes, and $\sigma_{As}$, $\sigma_{Bs}$ are the sublattices of sites $A$, $B$. The next-to-nearest and third-nearest neighbor hops, $t_2$ and $t_3$, are intrasublattice, so a wall site exchanges holes only with the carriers $\hat c_{\mathbf k\sigma}$ of its own sublattice. Either an itinerant hole is first absorbed at $B$, which costs the energy $D_{1s}$ of having two holes at $A$ and $B$, or the hole of $A$ is first emitted, which costs $D_{2s}$. Both sequences move the TLS from $A$ to $B$ with the second-order amplitude as follows
\begin{equation}
\tilde g_s=t_{As}t_{Bs}\Big(\frac{1}{D_{1s}}+\frac{1}{D_{2s}}\Big),
\label{eq:gae}
\end{equation}
which, unlike $g_s$ above, contains no factor $d_{0s}/E_s$. Interestingly, when $A$ and $B$ are on different sublattices, $\hat H_t$ maps onto the Anderson impurity model~\cite{Anderson1961} in a field $\epsilon_s$ (the position of the wall hole is the impurity spin, the sublattice of the carrier is the carrier spin), whose transverse exchange to second order is $2\tilde g_s$ (antiferromagnetic, since $D_{1s},D_{2s}>0$). To lowest order this process gives a rate linear in $T$ for the flat density of the classical moves, as long as $T$ exceeds the Kondo temperatures of the TLS. We do not solve this Kondo glass model here, as it is beyond the scope of this paper.

We note that blindly inserting parameters of our glasses  gives us non-universal model-dependent numbers and for a limited class of TLSs they come out too small compared to experiment (also the coupling $g_s$  does depend on the splitting for Coulombic forces, through the factor $d_{0s}/E_s$). However, we know that our model is incomplete and too simplistic (quantum spin effects are omitted as well as multi-hole moves abundant in larger systems). All in all,  our models grossly underestimate the number of TLS but serve their role by explicitly demonstrating that flat density of states and the emergence of TLS are possible in a broad range of concrete systems. In experimentally relevant systems we expect abundance of TLS in the charged domain wall glass - involving both quantum spin rearrangements, single- and multi-hole tunnelings, and the combination thereof. 

\section{Strange specific heat}
\label{app:heat}

We are now turning to thermodynamics of the charged glass coupled to the pseudogapped holes. The goal is to explain the anomalous specific heat in the cuprates which includes two phenomena: (i) a logarithmic growth of the normal-state electronic specific heat, $C/T\propto\ln(1/T)$, at low temperatures~\cite{Michon2019,Girod2021}, and (ii) a linear-in-$T$ term that survives deep in the superconducting state~\cite{Wen2004}, where a clean $d$-wave gap alone would give $C\propto T^2$.

We now show that these anomalies follow naturally from our picture: pseudogapped itinerant holes and glassy holes on the walls. The theory is  largely textbook and we reiterate it below. 
Consider a single TLS. Its partition function is
\begin{equation}
Z=2\cosh\frac{E}{2T},
\label{eq:Z1}
\end{equation}
where $E=\sqrt{\epsilon^2+d_0^2}$ is its splitting. Its mean energy is $-(E/2)\tanh(E/2T)$, and its specific heat is
\begin{equation}
C_1=\frac{(E/2T)^2}{\cosh^2(E/2T)},
\label{eq:C1}
\end{equation}
The total (``anomalous'') specific heat of the TLSs per Cu site is obtained by integrating over their density of states, $n(E)$:
\begin{equation}
C_a=\int_0^\infty dE\,n(E)\,\frac{(E/2T)^2}{\cosh^2(E/2T)}=\frac{\pi^2}{6}\,n_0\,T\equiv\gamma_aT,
\label{eq:CuMain}
\end{equation}
where the second equality holds for the flat density, $n(E)=n_0$.  It is linear in temperature.

In the elementary approach, with the itinerant holes treated as a Fermi gas, their specific heat is linear in temperature as well (in the normal state),
\begin{equation}
C_n=\gamma_nT,\qquad\gamma_n=\frac{\pi^2}{3}\,N_F,
\label{eq:CcMain}
\end{equation}
where $N_F$ is the density of states of the itinerant holes per Cu site at the Fermi level. The ratio of the two linear terms is
\begin{equation}
\frac{\gamma_a}{\gamma_n}=\frac{n_0}{2N_F}.
\label{eq:gammaratioMain}
\end{equation}
However, this is not the entire story. As was first pointed out by Varma \emph{et al.}~\cite{Varma1989}, coupling of the carriers to excitations with a flat spectrum leads to marginal Fermi liquid behavior, and a flat density of TLSs provides such a spectrum~\cite{Tulipman2024}. The argument goes as follows.
 At $T=0$ the rate of Eq.~(\ref{eq:taulin}) fixes the imaginary part of the retarded self-energy of a hole,
\begin{equation}
{\rm Im}\,\Sigma(\omega)=-\frac{\hbar}{2\tau(\omega)}=-\frac{\pi}{2}\,\lambda\,|\omega|,\qquad\lambda=2N_Fn_0\bar g^2,
\label{eq:ImSigmaMain}
\end{equation}
for $|\omega|<W$, the upper edge of the flat density. The Kramers-Kronig relation then gives
\begin{equation}
\begin{split}
{\rm Re}\,\Sigma(\omega)&=\frac1\pi\,{\rm P}\!\!\int_{-W}^{W}d\omega'\,\frac{{\rm Im}\,\Sigma(\omega')}{\omega'-\omega}\\
&=-\frac{\lambda}{2}\,\omega\ln\frac{W^2-\omega^2}{\omega^2}\approx-\lambda\,\omega\ln\frac{W}{|\omega|},
\end{split}
\label{eq:ReSigmaMain}
\end{equation}
which is the marginal Fermi liquid. Hence $m^*/m=1-\partial_\omega{\rm Re}\,\Sigma\approx1+\lambda\ln(W/T)$ and
\begin{equation}
\frac{C}{T}=\gamma_n\Big[1+\lambda\ln\frac{W}{T}\Big]+\gamma_a,\qquad T\ll W.
\label{eq:CoverTMain}
\end{equation}
The same $\lambda$ sets the slope of the resistivity: $\alpha=(\pi^3/4)\lambda$ by Eq.~(\ref{eq:alphaTLS}).

If the itinerant holes pair up and condense into a superconductor, their normal contribution to thermodynamics is gapped out. However, the anomalous TLS contribution remains, as seen in experiment. 

\section{Planckian universality}
\label{app:univ}

While some aspects of the anomalous transport and thermodynamics are naturally explained by the charged glass, the theory is not satisfying because neither is universal. The ``Planckian coefficient'' in Eq.~(\ref{eq:alphaTLS}) explicitly depends on the density of the TLSs, $n_0$, and on their coupling to the itinerant holes, $\bar g$, and so does the coefficient of the logarithm in the specific heat, $\lambda=2N_Fn_0\bar g^2$. Both vary from model to model and glass to glass, while the measured $\alpha$ is of order one across the cuprates and other strange metals~\cite{Bruin2013,Legros2019}. A similar puzzle is known in insulating glasses, where a dimensionless combination of the density of TLSs and of their coupling to phonons is nearly the same in all of them~\cite{ZellerPohl1971,Pohl2002,LeggettVural2013}. 

While there is no complete resolution to this glass puzzle, there exists a convincing theory by Yu and Leggett that qualitatively explains it through the interaction between the TLSs~\cite{YuLeggett1988,Yu1989}. Inspired by this early work, we put together a similar interacting theory of charge glass TLS that gives rise to the desired Planckian universality in transport. The key ingredient is frustrating interaction between the TLS mediated by the Friedel oscillations of the carriers (here we assume a circular Fermi surface, as its geometry affects only numerical factors of order one and is not the point of the argument). A similar problem was considered by Larkin and the author~\cite{GalitskiLarkin2002}, and we largely repeat key arguments from it.

Write the coupling in Eq.~(\ref{eq:Htr}) as $u_{As}\ket{A}\bra{A}_s+u_{Bs}\ket{B}\bra{B}_s=\bar u_s+\frac12\,\delta u_s\,\hat\tau^z_s$, where $\bar u_s=(u_{As}+u_{Bs})/2$ and $\delta u_s=u_{Bs}-u_{As}$. A TLS that moves from $A$ to $B$ changes the density of the holes around it, and other TLSs couple to this change. To second order in $\delta u$, two TLSs $i$ and $j$ a distance $r_{ij}$ apart are coupled by a Ruderman--Kittel--Kasuya--Yosida (RKKY) type interaction as
\begin{equation}
\begin{split}
\hat H_J&=-\sum_{i<j}J_{ij}\,\hat\tau^z_i\hat\tau^z_j,\\
J_{ij}&=\frac{N_Fa^2}{8\pi}\,\delta u_i\,\delta u_j\,\frac{\sin(2k_Fr_{ij})}{r_{ij}^2},
\end{split}
\label{eq:Juniv}
\end{equation}
where $k_F$ is the Fermi wave vector, $\delta u$ is taken at the momentum transfer $2k_F$, and $k_Fr_{ij}\gg1$. The sign of $J_{ij}$ alternates with the distance, which makes the interaction frustrating, and in two dimensions it falls as $r^{-2}$. 

For the $i$-th TLS the effective one-pseudospin Hamiltonian can be written as
\begin{equation}
\hat H_i=\frac12\underbrace{\Big(\epsilon_i-2\sum_{j\neq i}J_{ij}\,\tau^z_j\Big)}_{\tilde\epsilon_i}\hat\tau^z_i-\frac{d_{0i}}{2}\,\hat\tau^x_i,
\label{eq:huniv}
\end{equation}
where $\epsilon_i$ and $d_{0i}$ are those of Eq.~(\ref{eq:Htr}), and $\tau^z_j=\pm1$ are the states of the other TLSs.

The effective field the TLS feels is a random variable. Using the same method as considered by Larkin and the author in Ref.~\cite{GalitskiLarkin2002}, we calculate the distribution of these random fields as follows:
\begin{align}
P(h)&=\Big\langle\delta\Big(h-\sum_{j}J_{ij}\tau^z_j\Big)\Big\rangle\nonumber\\
&=\int\frac{dk}{2\pi}\,e^{ikh}\exp\Big\{-\frac{n_s}{a^2}\int d^2r\,\big\langle1-\cos[kJ(\mathbf r)]\big\rangle\Big\}\nonumber\\
&=\frac1\pi\,\frac{\eta_h}{h^2+\eta_h^2},\qquad\eta_h=\frac{n_s}{8}\,N_F\,\delta u^2,
\label{eq:Puniv}
\end{align}
where the average is over the random positions of the TLSs, $n_s$ of them per Cu site, and over their states. We assume that the coupling of TLS to the band holes $|\delta u_s|=\delta u$ is the same for all of them. Note that it is not a Gaussian, but a Lorentzian. The central limit theorem is not applicable here because the field is dominated by the few nearest TLSs: the probability that one of them produces a field above $h$ falls only as $1/h$, so the variance of a single contribution diverges. This is specific to an interaction that falls as $r^{-d}$ in $d$ dimensions, as the Friedel oscillation does. 

This is important because the width of the Lorentzian, $\eta_h$, is linear in the concentration of the TLSs, $n_s$. The number of TLSs per unit field near zero, $n_sP(0)=n_s/\pi\eta_h$, is therefore independent of $n_s$. As we show next, this is what makes the low-energy density of states of the TLSs universal.

Assuming abundant TLSs, we can neglect their bare asymmetries $\epsilon_i$ compared with the mutual fields, so that the full asymmetry of Eq.~(\ref{eq:huniv}) is $\tilde\epsilon_i\approx-2h_i$. The number of TLSs per Cu site and per unit $|\tilde\epsilon|$ at $|\tilde\epsilon|\ll\eta_h$ is then
\begin{equation}
n_{\max}=\frac{n_s}{\pi\,\eta_h}=\frac{8}{\pi\,N_F\,\delta u^2}.
\label{eq:nmax}
\end{equation}

To find the Planckian coefficient we also need the tunnel splittings. In the tunneling model~\cite{AHV1972,Phillips1972} they are spread evenly in $\ln d_0$ between $d_{\min}$ and $d_{\max}$. Let $L_d=\ln(d_{\max}/d_{\min})$. For $d_{\min}\ll T\ll d_{\max}$ the sum over the TLSs in Eq.~(\ref{eq:tauinel}) gives $n_0\,\bar g^2=n_{\max}\,\delta u^2/4L_d$. Both $N_F$ and $\delta u$ then cancel in Eq.~(\ref{eq:alphaTLS}):
\begin{equation}
\alpha=\frac{\pi^2}{L_d}.
\label{eq:alphauniv}
\end{equation}
The Planckian coefficient contains neither the charge, nor the dielectric constant, nor the coupling, nor the concentration of the TLSs. The same holds for the logarithm in the specific heat, $\lambda=4/\pi L_d$.

Below, we reiterate the main results in this ``universal'' regime. The transport scattering time is
\begin{equation}
\frac{\hbar}{\tau_{\rm tr}}=\frac{\hbar}{\tau_0}+\frac{\pi^2}{L_d}\,T.
\label{eq:tauuniv}
\end{equation}
The resistivity is $\rho=a^2/(e^2N_F\langle v_x^2\rangle\tau_{\rm tr})$, see Eq.~(\ref{eq:sigma}). The specific heat is
\begin{equation}
\frac{C}{T}=\frac{\pi^2}{3}\,N_F\Big[1+\frac{4}{\pi L_d}\ln\frac{W}{T}\Big]+\frac{4\pi}{3N_F\,\delta u^2}\,\frac{\ln(T/d_{\min})}{L_d}.
\label{eq:Cuniv}
\end{equation}
The last term is Eq.~(\ref{eq:CuMain}) with the density of the splittings $E=\sqrt{\tilde\epsilon^2+d_0^2}$, which is $n(E)=(n_{\max}/L_d)\ln(2E/d_{\min})$ for $d_{\min}\ll E\ll d_{\max}$. It holds to logarithmic accuracy.

\section{Conclusions}
This paper focuses on the role of dopant disorder in the cuprate properties, which most theoretical models of the cuprates leave out, with rare exceptions~\cite{Patel2023}. Here, we argue that charge disorder is central to the cuprate phase diagram because its potential pins the charged domain walls of a doped antiferromagnet into a glass, which gives rise to most of the anomalous properties. Crucially, the low-energy rearrangements of the charge glass are two-level systems with an approximately flat density of states, and itinerant holes scattering off of them give a linear-in-$T$ resistivity. The same two-level systems give a linear-in-$T$ specific heat that survives in the superconducting state, and a marginal-Fermi-liquid logarithm for the itinerant holes. The interactions between the two-level systems, mediated by the itinerant holes, makes the Planckian coefficient universal and of order one in the limit where they dominate the bare asymmetries of the two-level systems.

This picture is appealing in that it is generalizable to both other cuprates~\cite{Legros2019} and other anomalous superconductors~\cite{Dioguardi2013,Lee2023}. What has not been discussed in this paper is the elephant in the room - superconductivity. Here we just mention that our glass model of cuprates opens up many pairing channels. Examples include the exchange of the flips of two-level systems between the itinerant holes~\cite{Tulipman2024}, the absorption and emission of holes by the walls, and the motion of the fluctuating walls themselves where they escape pinning and may condense. Finally, small-scale Hubbard-style physics, e.g., involving localized hole pairs, remains viable (the smallest ``domain wall'' involves just two slightly delocalized charges on top of a dopant). Just about any channel does give a superconducting instability of various types and energy scales, but figuring out which one is actually realized in a particular material is difficult. Arguably, the dome itself is easier to explain with the same ingredient - the dopants - by invoking a self-consistent Abrikosov-Gorkov equation for the $d$-wave superconductor as discussed by the author in Ref.~\cite{Galitski2008}. The particular glue and the symmetry of the order parameter appear to be non-universal in our glassy TLS model of high-temperature superconductivity and will be reported in a separate publication with focus on specific material systems.  

However, these ideas motivate several experimental explorations which do not have to wait for a detailed theory. If the exchange of TLS flips is indeed essential for the high-temperature superconductivity, this can be tested by manipulating the charged potential and the glass, e.g., by moving the dopants. Disorder outside the CuO$_2$ planes is known to change the transition temperature $T_c$ at a fixed hole density~\cite{Fujita2005}, and layer-by-layer growth already allows to move dopants around~\cite{Gozar2008,Baiutti2015}. One can then compare films at the same doping and explore correlations of $T_c$ with the properties of the charge glass and its TLSs and with the static disorder of the dopants. A more direct test is a heterostructure that combines a two-dimensional superconductor with a gate-tunable transition~\cite{Sajadi2018,Fatemi2018} and a TLS-carrying glass, with the two controlled independently. That a neighboring layer can raise $T_c$ is known from FeSe on SrTiO$_3$ for example~\cite{Lee2014}.

\begin{acknowledgments}
This research was supported by DOE-BES (Grant No.\ DE-SC0001911). The author acknowledges the University of Maryland supercomputing resources (https://hpcc.umd.edu) made available for conducting all the computational research reported in this paper. The author is especially grateful to Anthropic for an ``AI for Science'' award, without which this work would not have been possible. \end{acknowledgments}

\section*{Disclosure on the use of AI tools}
The research direction, the core ideas and the models of this paper are the author's. Many of them were further developed in dialogue with Claude, under Anthropic's ``AI for Science'' program. Claude Code was central to all the computational work. The codes and the results were verified by adversarial review in independent sessions and by benchmarks against limiting cases. The codes were run on the UMD Zaratan cluster (nodes with 128 AMD EPYC 7763 cores and 512 GiB of memory). The analytical content of this paper was verified by AI but is straightforward and is easily hand-checkable. The paper was written by the author, except for a small part of the text (about 680 of 8,600 words, or 8\%: figure captions and a few sentences), which was edited by Claude and checked by the author, who is responsible for every statement and result in the paper.

\appendix
\section{Electron transport in the breathing lattice}
\label{app:phonons}

Consider the band $\varepsilon_{\mathbf k}=-2t(\cos k_xa+\cos k_ya)$ and independent Gaussian bond disorder of variance $w_t^2=t^2T/(K\xi^2)$. The Born scattering rate is $W_{\mathbf k\mathbf k'}=(2\pi/\hbar)\,\langle|V_{\mathbf k'\mathbf k}|^2\rangle\,\delta(\varepsilon_{\mathbf k}-\varepsilon_{\mathbf k'})$, where
\begin{equation}
\begin{split}
\langle|V_{\mathbf k'\mathbf k}|^2\rangle=\frac{2w_t^2}{N}\big[2&+\cos(k_x+k_x')a\\
&+\cos(k_y+k_y')a\big]
\end{split}
\label{eq:phA1}
\end{equation}
and $N$ is the number of sites.

Writing the correction to the Fermi function $f$ in an electric field $\mathbf E$ as $\delta f_{\mathbf k}=-(\partial f/\partial\varepsilon_{\mathbf k})\,e\,\mathbf E\cdot\boldsymbol\Lambda_{\mathbf k}$, the linearized Boltzmann equation reads $\mathbf v_{\mathbf k}=\sum_{\mathbf k'}W_{\mathbf k\mathbf k'}(\boldsymbol\Lambda_{\mathbf k}-\boldsymbol\Lambda_{\mathbf k'})$, where $v_x=(2ta/\hbar)\sin k_xa$. The kernel~(\ref{eq:phA1}) is a sum of products of functions of $\mathbf k$ and $\mathbf k'$. Hence $\Lambda_x=v_x\tau_{\rm tr}$ is the exact solution with
\begin{equation}
\frac{\hbar}{\tau_{\rm tr}}=4\pi w_t^2\Big[\nu\Big(2+\frac{\varepsilon^2}{8t^2}\Big)+\Phi\Big],
\label{eq:phA2}
\end{equation}
where $\nu=N^{-1}\sum_{\mathbf k}\delta(\varepsilon-\varepsilon_{\mathbf k})$ is the density of states per site and spin and $\Phi=N^{-1}\sum_{\mathbf k}\sin^2(k_xa)\,\delta(\varepsilon-\varepsilon_{\mathbf k})$.

On the square lattice
\begin{equation}
\nu=\frac{\mathcal K(\kappa)}{2\pi^2t},\qquad
\Phi=\frac{\mathcal E(\kappa)-(1-\kappa^2)\mathcal K(\kappa)}{\pi^2t},
\label{eq:phA3}
\end{equation}
where $\mathcal K$ and $\mathcal E$ are the complete elliptic integrals of modulus $\kappa=\sqrt{1-\varepsilon^2/16t^2}$. This gives
\begin{equation}
\frac{\hbar}{\tau_{\rm tr}}=\frac{4w_t^2}{\pi t}\big[\mathcal K(\kappa)+\mathcal E(\kappa)\big],\qquad
\sigma_{xx}=\frac{8e^2t^2}{\hbar^2}\,\Phi(\varepsilon_F)\,\tau_{\rm tr},
\label{eq:phA4}
\end{equation}
which is Eq.~(\ref{eq:rho}). At $\varepsilon_F=-2t$ we find $F=0.1995$ and $\hbar/\tau_{\rm tr}=4.29\,w_t^2/t$. Near the band bottom Eq.~(\ref{eq:phA4}) reduces to the Drude formula with $\hbar/\tau_{\rm tr}=4w_t^2/t$.

Below the phonon energies a mode of frequency $\omega$ contributes with the one-phonon weight $s(z)=z^2/\sinh^2z$, where $z=\hbar\omega/2T$. In the model~(\ref{eq:Hph}) the $x$ bonds stretch with $\omega_x(\mathbf q)=2\sqrt{K/M}\,|\sin(q_xa/2)|$ (likewise for $y$), and the kernel becomes
\begin{equation}
\langle|V_{\mathbf k'\mathbf k}|^2\rangle=\frac{2w_t^2}{N}\sum_{\mu=x,y}\big[1+\cos(k_\mu+k_\mu')a\big]\,s[z_\mu],
\label{eq:phA5}
\end{equation}
where $z_\mu=\hbar\omega_\mu(\mathbf k'-\mathbf k)/2T$.

This kernel does not factorize, and we solve the Boltzmann equation numerically on 1440 points of the Fermi surface at $0.85$ electrons per site. With $s=1$ the solution reproduces Eq.~(\ref{eq:rho}) to $10^{-5}$. The quantum curve of Fig.~\ref{fig:rho_lowT} equals $0.30$, $0.50$ and $0.90$ of the linear law at $76$, $106$ and $289$~K. Its local exponent $d\ln\rho/d\ln T$ lies between $2.7$ and $3.5$ from $5$ to $50$~K.

We see that the phonon scattering can not explain anomalous transport at low temperature. The theory becomes more interesting for flat phonon bands and in the presence of topological floppy modes~\cite{KaneLubensky2014}, not considered here. 

\section{Electron transport in a quantum antiferromagnet}
\label{app:magnons}

In order to study fluctuations in and near the N\'eel-ordered state, we need a model that actually has long-range order at nonzero temperature. This requires going to three dimensions and so we consider a layered model (for this appendix only), specifically the following $tJ$ Hamiltonian
\begin{equation}
\begin{split}
H={}&-\sum_{ij,\sigma}t_{ij}\,\hat P\,c^\dagger_{i\sigma}c_{j\sigma}\,\hat P-\mu\sum_i n_i\\
&+J\sum_{\langle ij\rangle}\left(\mathbf S_i\cdot\mathbf S_j-\frac{n_in_j}{4}\right)\\
&+J_\perp\sum_{\langle ij\rangle_\perp}\left(\mathbf S_i\cdot\mathbf S_j-\frac{n_in_j}{4}\right),
\end{split}
\label{eq:HtJ}
\end{equation}
where $t_{ij}=t_1$, $t_2$, $t_3$ on first, second and third neighbors within a CuO$_2$ plane, $\hat P$ removes double occupancy, $n_i$ is the electron number and $\mathbf S_i$ the spin-1/2 operator on site $i$. $\langle ij\rangle$ are nearest neighbors within a plane, $\langle ij\rangle_\perp$ sites stacked in adjacent planes, and $J_\perp\ll J$ is the interlayer exchange.

A $t_1$ hop between antiparallel nearest neighbors leaves a misaligned spin behind the hole, and further hops a string of them. The exchange term flips misaligned pairs back, and the hole moves as a spin polaron~\cite{Trugman1988,KaneLeeRead1989,MartinezHorsch1991}. Its energy is $\varepsilon(\mathbf k)=\hbar^2k^2/2m$ and its velocity $\mathbf v=\hbar\mathbf k/m$, where $\mathbf k$ is the wave vector from a band minimum at $(\pm\pi/2a,\pm\pi/2a)$ and $m$ the polaron mass averaged over directions.

Spin waves have energy $(\hbar\omega_{\mathbf q})^2=(\hbar v_sq)^2+4(\hbar\omega_\perp)^2\sin^2(q_zd/2)$, $\mathbf q$ the in-plane magnon wave vector, $q_z$ the wave vector across the planes, $d$ the interlayer spacing, $v_s$ the spin-wave velocity, and $\hbar\omega_\perp=S\sqrt{8JJ_\perp}$ in linear spin-wave theory, $S=1/2$.

Absorbing or emitting one magnon at small $q$ requires $\hbar\mathbf v\cdot\mathbf q=\pm\hbar\omega_{\mathbf q}$ with $\hbar\omega_{\mathbf q}\ge\hbar v_sq$, impossible for $v<v_s$. For cuprate parameters polarons near the band minimum are slower than spin waves. The spins then move faster than the hole, no frozen snapshot of the background applies, and one-magnon scattering is blocked.

The leading process absorbs a magnon $\mathbf q$ and emits a magnon $\mathbf q'$ of the same energy, transferring momentum $\hbar(\mathbf q-\mathbf q')$. Its amplitude stays finite at small $q$~\cite{Bruegger2006}. For $\hbar\omega_\perp\ll T\ll E_F$ the sheet resistance per plane scales as
\begin{equation}
\rho\propto\frac{\hbar a^2}{e^2p}\,\frac{T^5}{\chi^2(\hbar v_s)^6E_F},
\label{eq:rhomag}
\end{equation}
$p$ the number of holes per Cu, $\chi$ the transverse spin susceptibility per unit area, and $E_F$ the hole Fermi energy from the band minimum.

Eq.~(\ref{eq:rhomag}) is the leading order in $v_F/v_s$, $v_F$ the Fermi velocity, and requires $v_F<v_s$, $T\ll\chi(\hbar v_s)^2$ and $a\ll\hbar v_s/T\ll\xi_{\rm AF}$, $\xi_{\rm AF}$ the spin correlation length and $\chi(\hbar v_s)^2$ the spin stiffness. For $T\ll\hbar\omega_\perp$ the magnons are three-dimensional, and the power becomes $T^7$.
These extremely large powers render this type of magnon scattering completely irrelevant in the low-temperature strange metal.  We conclude that the spin waves certainly give no linear-in-$T$ range in this window.

\clearpage
\bibliography{mainv30_refs}

\begin{thebibliography}{62}%
\makeatletter
\providecommand \@ifxundefined [1]{%
 \@ifx{#1\undefined}
}%
\providecommand \@ifnum [1]{%
 \ifnum #1\expandafter \@firstoftwo
 \else \expandafter \@secondoftwo
 \fi
}%
\providecommand \@ifx [1]{%
 \ifx #1\expandafter \@firstoftwo
 \else \expandafter \@secondoftwo
 \fi
}%
\providecommand \natexlab [1]{#1}%
\providecommand \enquote  [1]{``#1''}%
\providecommand \bibnamefont  [1]{#1}%
\providecommand \bibfnamefont [1]{#1}%
\providecommand \citenamefont [1]{#1}%
\providecommand \href@noop [0]{\@secondoftwo}%
\providecommand \href [0]{\begingroup \@sanitize@url \@href}%
\providecommand \@href[1]{\@@startlink{#1}\@@href}%
\providecommand \@@href[1]{\endgroup#1\@@endlink}%
\providecommand \@sanitize@url [0]{\catcode `\\12\catcode `\$12\catcode
  `\&12\catcode `\#12\catcode `\^12\catcode `\_12\catcode `\%12\relax}%
\providecommand \@@startlink[1]{}%
\providecommand \@@endlink[0]{}%
\providecommand \url  [0]{\begingroup\@sanitize@url \@url }%
\providecommand \@url [1]{\endgroup\@href {#1}{\urlprefix }}%
\providecommand \urlprefix  [0]{URL }%
\providecommand \Eprint [0]{\href }%
\providecommand \doibase [0]{https://doi.org/}%
\providecommand \selectlanguage [0]{\@gobble}%
\providecommand \bibinfo  [0]{\@secondoftwo}%
\providecommand \bibfield  [0]{\@secondoftwo}%
\providecommand \translation [1]{[#1]}%
\providecommand \BibitemOpen [0]{}%
\providecommand \bibitemStop [0]{}%
\providecommand \bibitemNoStop [0]{.\EOS\space}%
\providecommand \EOS [0]{\spacefactor3000\relax}%
\providecommand \BibitemShut  [1]{\csname bibitem#1\endcsname}%
\let\auto@bib@innerbib\@empty
\bibitem [{\citenamefont {Takagi}\ \emph {et~al.}(1992)\citenamefont {Takagi},
  \citenamefont {Batlogg}, \citenamefont {Kao}, \citenamefont {Kwo},
  \citenamefont {Cava}, \citenamefont {Krajewski},\ and\ \citenamefont
  {Peck}}]{Takagi1992}%
  \BibitemOpen
  \bibfield  {author} {\bibinfo {author} {\bibfnamefont {H.}~\bibnamefont
  {Takagi}}, \bibinfo {author} {\bibfnamefont {B.}~\bibnamefont {Batlogg}},
  \bibinfo {author} {\bibfnamefont {H.~L.}\ \bibnamefont {Kao}}, \bibinfo
  {author} {\bibfnamefont {J.}~\bibnamefont {Kwo}}, \bibinfo {author}
  {\bibfnamefont {R.~J.}\ \bibnamefont {Cava}}, \bibinfo {author}
  {\bibfnamefont {J.~J.}\ \bibnamefont {Krajewski}},\ and\ \bibinfo {author}
  {\bibfnamefont {W.~F.}\ \bibnamefont {Peck}, \bibfnamefont {Jr.}},\
  }\bibfield  {title} {\bibinfo {title} {Systematic evolution of
  temperature-dependent resistivity in {La$_{2-x}$Sr$_x$CuO$_4$}},\ }\href
  {https://doi.org/10.1103/PhysRevLett.69.2975} {\bibfield  {journal} {\bibinfo
   {journal} {Phys. Rev. Lett.}\ }\textbf {\bibinfo {volume} {69}},\ \bibinfo
  {pages} {2975} (\bibinfo {year} {1992})}\BibitemShut {NoStop}%
\bibitem [{\citenamefont {Bruin}\ \emph {et~al.}(2013)\citenamefont {Bruin},
  \citenamefont {Sakai}, \citenamefont {Perry},\ and\ \citenamefont
  {Mackenzie}}]{Bruin2013}%
  \BibitemOpen
  \bibfield  {author} {\bibinfo {author} {\bibfnamefont {J.~A.~N.}\
  \bibnamefont {Bruin}}, \bibinfo {author} {\bibfnamefont {H.}~\bibnamefont
  {Sakai}}, \bibinfo {author} {\bibfnamefont {R.~S.}\ \bibnamefont {Perry}},\
  and\ \bibinfo {author} {\bibfnamefont {A.~P.}\ \bibnamefont {Mackenzie}},\
  }\bibfield  {title} {\bibinfo {title} {Similarity of scattering rates in
  metals showing {$T$}-linear resistivity},\ }\href
  {https://doi.org/10.1126/science.1227612} {\bibfield  {journal} {\bibinfo
  {journal} {Science}\ }\textbf {\bibinfo {volume} {339}},\ \bibinfo {pages}
  {804} (\bibinfo {year} {2013})}\BibitemShut {NoStop}%
\bibitem [{\citenamefont {Legros}\ \emph {et~al.}(2019)\citenamefont {Legros},
  \citenamefont {Benhabib}, \citenamefont {Tabis}, \citenamefont
  {Lalibert{\'e}}, \citenamefont {Dion}, \citenamefont {Lizaire}, \citenamefont
  {Vignolle}, \citenamefont {Vignolles}, \citenamefont {Raffy}, \citenamefont
  {Li}, \citenamefont {Auban-Senzier}, \citenamefont {Doiron-Leyraud},
  \citenamefont {Fournier}, \citenamefont {Colson}, \citenamefont {Taillefer},\
  and\ \citenamefont {Proust}}]{Legros2019}%
  \BibitemOpen
  \bibfield  {author} {\bibinfo {author} {\bibfnamefont {A.}~\bibnamefont
  {Legros}}, \bibinfo {author} {\bibfnamefont {S.}~\bibnamefont {Benhabib}},
  \bibinfo {author} {\bibfnamefont {W.}~\bibnamefont {Tabis}}, \bibinfo
  {author} {\bibfnamefont {F.}~\bibnamefont {Lalibert{\'e}}}, \bibinfo {author}
  {\bibfnamefont {M.}~\bibnamefont {Dion}}, \bibinfo {author} {\bibfnamefont
  {M.}~\bibnamefont {Lizaire}}, \bibinfo {author} {\bibfnamefont
  {B.}~\bibnamefont {Vignolle}}, \bibinfo {author} {\bibfnamefont
  {D.}~\bibnamefont {Vignolles}}, \bibinfo {author} {\bibfnamefont
  {H.}~\bibnamefont {Raffy}}, \bibinfo {author} {\bibfnamefont {Z.~Z.}\
  \bibnamefont {Li}}, \bibinfo {author} {\bibfnamefont {P.}~\bibnamefont
  {Auban-Senzier}}, \bibinfo {author} {\bibfnamefont {N.}~\bibnamefont
  {Doiron-Leyraud}}, \bibinfo {author} {\bibfnamefont {P.}~\bibnamefont
  {Fournier}}, \bibinfo {author} {\bibfnamefont {D.}~\bibnamefont {Colson}},
  \bibinfo {author} {\bibfnamefont {L.}~\bibnamefont {Taillefer}},\ and\
  \bibinfo {author} {\bibfnamefont {C.}~\bibnamefont {Proust}},\ }\bibfield
  {title} {\bibinfo {title} {Universal {$T$}-linear resistivity and {P}lanckian
  dissipation in overdoped cuprates},\ }\href
  {https://doi.org/10.1038/s41567-018-0334-2} {\bibfield  {journal} {\bibinfo
  {journal} {Nat. Phys.}\ }\textbf {\bibinfo {volume} {15}},\ \bibinfo {pages}
  {142} (\bibinfo {year} {2019})}\BibitemShut {NoStop}%
\bibitem [{\citenamefont {Bloch}(1930)}]{Bloch1930}%
  \BibitemOpen
  \bibfield  {author} {\bibinfo {author} {\bibfnamefont {F.}~\bibnamefont
  {Bloch}},\ }\bibfield  {title} {\bibinfo {title} {Zum elektrischen
  widerstandsgesetz bei tiefen temperaturen},\ }\href
  {https://doi.org/10.1007/BF01341426} {\bibfield  {journal} {\bibinfo
  {journal} {Z. Phys.}\ }\textbf {\bibinfo {volume} {59}},\ \bibinfo {pages}
  {208} (\bibinfo {year} {1930})}\BibitemShut {NoStop}%
\bibitem [{\citenamefont {Gr{\"u}neisen}(1933)}]{Gruneisen1933}%
  \BibitemOpen
  \bibfield  {author} {\bibinfo {author} {\bibfnamefont {E.}~\bibnamefont
  {Gr{\"u}neisen}},\ }\bibfield  {title} {\bibinfo {title} {Die
  abh{\"a}ngigkeit des elektrischen widerstandes reiner metalle von der
  temperatur},\ }\href {https://doi.org/10.1002/andp.19334080504} {\bibfield
  {journal} {\bibinfo  {journal} {Ann. Phys. (Leipzig)}\ }\textbf {\bibinfo
  {volume} {408}},\ \bibinfo {pages} {530} (\bibinfo {year}
  {1933})}\BibitemShut {NoStop}%
\bibitem [{\citenamefont {Galitski}(2008)}]{Galitski2008}%
  \BibitemOpen
  \bibfield  {author} {\bibinfo {author} {\bibfnamefont {V.}~\bibnamefont
  {Galitski}},\ }\bibfield  {title} {\bibinfo {title} {Mesoscopic gap
  fluctuations in an unconventional superconductor},\ }\href
  {https://doi.org/10.1103/PhysRevB.77.100502} {\bibfield  {journal} {\bibinfo
  {journal} {Phys. Rev. B}\ }\textbf {\bibinfo {volume} {77}},\ \bibinfo
  {pages} {100502} (\bibinfo {year} {2008})}\BibitemShut {NoStop}%
\bibitem [{\citenamefont {Tranquada}\ \emph {et~al.}(1995)\citenamefont
  {Tranquada}, \citenamefont {Sternlieb}, \citenamefont {Axe}, \citenamefont
  {Nakamura},\ and\ \citenamefont {Uchida}}]{Tranquada1995}%
  \BibitemOpen
  \bibfield  {author} {\bibinfo {author} {\bibfnamefont {J.~M.}\ \bibnamefont
  {Tranquada}}, \bibinfo {author} {\bibfnamefont {B.~J.}\ \bibnamefont
  {Sternlieb}}, \bibinfo {author} {\bibfnamefont {J.~D.}\ \bibnamefont {Axe}},
  \bibinfo {author} {\bibfnamefont {Y.}~\bibnamefont {Nakamura}},\ and\
  \bibinfo {author} {\bibfnamefont {S.}~\bibnamefont {Uchida}},\ }\bibfield
  {title} {\bibinfo {title} {Evidence for stripe correlations of spins and
  holes in copper oxide superconductors},\ }\href
  {https://doi.org/10.1038/375561a0} {\bibfield  {journal} {\bibinfo  {journal}
  {Nature}\ }\textbf {\bibinfo {volume} {375}},\ \bibinfo {pages} {561}
  (\bibinfo {year} {1995})}\BibitemShut {NoStop}%
\bibitem [{\citenamefont {Chernyshev}\ \emph {et~al.}(2002)\citenamefont
  {Chernyshev}, \citenamefont {White},\ and\ \citenamefont
  {Castro~Neto}}]{Chernyshev2002}%
  \BibitemOpen
  \bibfield  {author} {\bibinfo {author} {\bibfnamefont {A.~L.}\ \bibnamefont
  {Chernyshev}}, \bibinfo {author} {\bibfnamefont {S.~R.}\ \bibnamefont
  {White}},\ and\ \bibinfo {author} {\bibfnamefont {A.~H.}\ \bibnamefont
  {Castro~Neto}},\ }\bibfield  {title} {\bibinfo {title} {Stripe as an
  effective one-dimensional band of composite excitations},\ }\href
  {https://doi.org/10.1103/PhysRevB.65.214527} {\bibfield  {journal} {\bibinfo
  {journal} {Phys. Rev. B}\ }\textbf {\bibinfo {volume} {65}},\ \bibinfo
  {pages} {214527} (\bibinfo {year} {2002})}\BibitemShut {NoStop}%
\bibitem [{\citenamefont {Tranquada}\ \emph {et~al.}(1996)\citenamefont
  {Tranquada}, \citenamefont {Axe}, \citenamefont {Ichikawa}, \citenamefont
  {Nakamura}, \citenamefont {Uchida},\ and\ \citenamefont
  {Nachumi}}]{Tranquada1996}%
  \BibitemOpen
  \bibfield  {author} {\bibinfo {author} {\bibfnamefont {J.~M.}\ \bibnamefont
  {Tranquada}}, \bibinfo {author} {\bibfnamefont {J.~D.}\ \bibnamefont {Axe}},
  \bibinfo {author} {\bibfnamefont {N.}~\bibnamefont {Ichikawa}}, \bibinfo
  {author} {\bibfnamefont {Y.}~\bibnamefont {Nakamura}}, \bibinfo {author}
  {\bibfnamefont {S.}~\bibnamefont {Uchida}},\ and\ \bibinfo {author}
  {\bibfnamefont {B.}~\bibnamefont {Nachumi}},\ }\bibfield  {title} {\bibinfo
  {title} {Neutron-scattering study of stripe-phase order of holes and spins in
  {La$_{1.48}$Nd$_{0.4}$Sr$_{0.12}$CuO$_4$}},\ }\href
  {https://doi.org/10.1103/PhysRevB.54.7489} {\bibfield  {journal} {\bibinfo
  {journal} {Phys. Rev. B}\ }\textbf {\bibinfo {volume} {54}},\ \bibinfo
  {pages} {7489} (\bibinfo {year} {1996})}\BibitemShut {NoStop}%
\bibitem [{\citenamefont {H{\"u}cker}\ \emph {et~al.}(2011)\citenamefont
  {H{\"u}cker}, \citenamefont {v.~Zimmermann}, \citenamefont {Gu},
  \citenamefont {Xu}, \citenamefont {Wen}, \citenamefont {Xu}, \citenamefont
  {Kang}, \citenamefont {Zheludev},\ and\ \citenamefont
  {Tranquada}}]{Hucker2011}%
  \BibitemOpen
  \bibfield  {author} {\bibinfo {author} {\bibfnamefont {M.}~\bibnamefont
  {H{\"u}cker}}, \bibinfo {author} {\bibfnamefont {M.}~\bibnamefont
  {v.~Zimmermann}}, \bibinfo {author} {\bibfnamefont {G.~D.}\ \bibnamefont
  {Gu}}, \bibinfo {author} {\bibfnamefont {Z.~J.}\ \bibnamefont {Xu}}, \bibinfo
  {author} {\bibfnamefont {J.~S.}\ \bibnamefont {Wen}}, \bibinfo {author}
  {\bibfnamefont {G.}~\bibnamefont {Xu}}, \bibinfo {author} {\bibfnamefont
  {H.~J.}\ \bibnamefont {Kang}}, \bibinfo {author} {\bibfnamefont
  {A.}~\bibnamefont {Zheludev}},\ and\ \bibinfo {author} {\bibfnamefont
  {J.~M.}\ \bibnamefont {Tranquada}},\ }\bibfield  {title} {\bibinfo {title}
  {Stripe order in superconducting {La$_{2-x}$Ba$_x$CuO$_4$} ($0.095 \leq x
  \leq 0.155$)},\ }\href {https://doi.org/10.1103/PhysRevB.83.104506}
  {\bibfield  {journal} {\bibinfo  {journal} {Phys. Rev. B}\ }\textbf {\bibinfo
  {volume} {83}},\ \bibinfo {pages} {104506} (\bibinfo {year}
  {2011})}\BibitemShut {NoStop}%
\bibitem [{\citenamefont {Metropolis}\ \emph {et~al.}(1953)\citenamefont
  {Metropolis}, \citenamefont {Rosenbluth}, \citenamefont {Rosenbluth},
  \citenamefont {Teller},\ and\ \citenamefont {Teller}}]{Metropolis1953}%
  \BibitemOpen
  \bibfield  {author} {\bibinfo {author} {\bibfnamefont {N.}~\bibnamefont
  {Metropolis}}, \bibinfo {author} {\bibfnamefont {A.~W.}\ \bibnamefont
  {Rosenbluth}}, \bibinfo {author} {\bibfnamefont {M.~N.}\ \bibnamefont
  {Rosenbluth}}, \bibinfo {author} {\bibfnamefont {A.~H.}\ \bibnamefont
  {Teller}},\ and\ \bibinfo {author} {\bibfnamefont {E.}~\bibnamefont
  {Teller}},\ }\bibfield  {title} {\bibinfo {title} {Equation of state
  calculations by fast computing machines},\ }\href
  {https://doi.org/10.1063/1.1699114} {\bibfield  {journal} {\bibinfo
  {journal} {J. Chem. Phys.}\ }\textbf {\bibinfo {volume} {21}},\ \bibinfo
  {pages} {1087} (\bibinfo {year} {1953})}\BibitemShut {NoStop}%
\bibitem [{\citenamefont {Kirkpatrick}\ \emph {et~al.}(1983)\citenamefont
  {Kirkpatrick}, \citenamefont {Gelatt},\ and\ \citenamefont
  {Vecchi}}]{Kirkpatrick1983}%
  \BibitemOpen
  \bibfield  {author} {\bibinfo {author} {\bibfnamefont {S.}~\bibnamefont
  {Kirkpatrick}}, \bibinfo {author} {\bibfnamefont {C.~D.}\ \bibnamefont
  {Gelatt}, \bibfnamefont {Jr.}},\ and\ \bibinfo {author} {\bibfnamefont
  {M.~P.}\ \bibnamefont {Vecchi}},\ }\bibfield  {title} {\bibinfo {title}
  {Optimization by simulated annealing},\ }\href
  {https://doi.org/10.1126/science.220.4598.671} {\bibfield  {journal}
  {\bibinfo  {journal} {Science}\ }\textbf {\bibinfo {volume} {220}},\ \bibinfo
  {pages} {671} (\bibinfo {year} {1983})}\BibitemShut {NoStop}%
\bibitem [{\citenamefont {Anderson}\ \emph {et~al.}(1972)\citenamefont
  {Anderson}, \citenamefont {Halperin},\ and\ \citenamefont {Varma}}]{AHV1972}%
  \BibitemOpen
  \bibfield  {author} {\bibinfo {author} {\bibfnamefont {P.~W.}\ \bibnamefont
  {Anderson}}, \bibinfo {author} {\bibfnamefont {B.~I.}\ \bibnamefont
  {Halperin}},\ and\ \bibinfo {author} {\bibfnamefont {C.~M.}\ \bibnamefont
  {Varma}},\ }\bibfield  {title} {\bibinfo {title} {Anomalous low-temperature
  thermal properties of glasses and spin glasses},\ }\href
  {https://doi.org/10.1080/14786437208229210} {\bibfield  {journal} {\bibinfo
  {journal} {Philos. Mag.}\ }\textbf {\bibinfo {volume} {25}},\ \bibinfo
  {pages} {1} (\bibinfo {year} {1972})}\BibitemShut {NoStop}%
\bibitem [{\citenamefont {Phillips}(1972)}]{Phillips1972}%
  \BibitemOpen
  \bibfield  {author} {\bibinfo {author} {\bibfnamefont {W.~A.}\ \bibnamefont
  {Phillips}},\ }\bibfield  {title} {\bibinfo {title} {Tunneling states in
  amorphous solids},\ }\href {https://doi.org/10.1007/BF00660072} {\bibfield
  {journal} {\bibinfo  {journal} {J. Low Temp. Phys.}\ }\textbf {\bibinfo
  {volume} {7}},\ \bibinfo {pages} {351} (\bibinfo {year} {1972})}\BibitemShut
  {NoStop}%
\bibitem [{\citenamefont {Black}\ \emph {et~al.}(1979)\citenamefont {Black},
  \citenamefont {Gyorffy},\ and\ \citenamefont {J{\"a}ckle}}]{Black1979}%
  \BibitemOpen
  \bibfield  {author} {\bibinfo {author} {\bibfnamefont {J.~L.}\ \bibnamefont
  {Black}}, \bibinfo {author} {\bibfnamefont {B.~L.}\ \bibnamefont {Gyorffy}},\
  and\ \bibinfo {author} {\bibfnamefont {J.}~\bibnamefont {J{\"a}ckle}},\
  }\bibfield  {title} {\bibinfo {title} {On the resistivity due to two-level
  systems in metallic glasses},\ }\href
  {https://doi.org/10.1080/01418637908227171} {\bibfield  {journal} {\bibinfo
  {journal} {Philos. Mag. B}\ }\textbf {\bibinfo {volume} {40}},\ \bibinfo
  {pages} {331} (\bibinfo {year} {1979})}\BibitemShut {NoStop}%
\bibitem [{\citenamefont {Bashan}\ \emph {et~al.}(2024)\citenamefont {Bashan},
  \citenamefont {Tulipman}, \citenamefont {Schmalian},\ and\ \citenamefont
  {Berg}}]{Bashan2024}%
  \BibitemOpen
  \bibfield  {author} {\bibinfo {author} {\bibfnamefont {N.}~\bibnamefont
  {Bashan}}, \bibinfo {author} {\bibfnamefont {E.}~\bibnamefont {Tulipman}},
  \bibinfo {author} {\bibfnamefont {J.}~\bibnamefont {Schmalian}},\ and\
  \bibinfo {author} {\bibfnamefont {E.}~\bibnamefont {Berg}},\ }\bibfield
  {title} {\bibinfo {title} {Tunable non-{F}ermi liquid phase from coupling to
  two-level systems},\ }\href {https://doi.org/10.1103/PhysRevLett.132.236501}
  {\bibfield  {journal} {\bibinfo  {journal} {Phys. Rev. Lett.}\ }\textbf
  {\bibinfo {volume} {132}},\ \bibinfo {pages} {236501} (\bibinfo {year}
  {2024})}\BibitemShut {NoStop}%
\bibitem [{\citenamefont {Tulipman}\ \emph {et~al.}(2024)\citenamefont
  {Tulipman}, \citenamefont {Bashan}, \citenamefont {Schmalian},\ and\
  \citenamefont {Berg}}]{Tulipman2024}%
  \BibitemOpen
  \bibfield  {author} {\bibinfo {author} {\bibfnamefont {E.}~\bibnamefont
  {Tulipman}}, \bibinfo {author} {\bibfnamefont {N.}~\bibnamefont {Bashan}},
  \bibinfo {author} {\bibfnamefont {J.}~\bibnamefont {Schmalian}},\ and\
  \bibinfo {author} {\bibfnamefont {E.}~\bibnamefont {Berg}},\ }\bibfield
  {title} {\bibinfo {title} {Solvable models of two-level systems coupled to
  itinerant electrons: Robust non-{F}ermi liquid and quantum critical
  pairing},\ }\href {https://doi.org/10.1103/PhysRevB.110.155118} {\bibfield
  {journal} {\bibinfo  {journal} {Phys. Rev. B}\ }\textbf {\bibinfo {volume}
  {110}},\ \bibinfo {pages} {155118} (\bibinfo {year} {2024})}\BibitemShut
  {NoStop}%
\bibitem [{\citenamefont {Varma}\ \emph {et~al.}(1989)\citenamefont {Varma},
  \citenamefont {Littlewood}, \citenamefont {Schmitt-Rink}, \citenamefont
  {Abrahams},\ and\ \citenamefont {Ruckenstein}}]{Varma1989}%
  \BibitemOpen
  \bibfield  {author} {\bibinfo {author} {\bibfnamefont {C.~M.}\ \bibnamefont
  {Varma}}, \bibinfo {author} {\bibfnamefont {P.~B.}\ \bibnamefont
  {Littlewood}}, \bibinfo {author} {\bibfnamefont {S.}~\bibnamefont
  {Schmitt-Rink}}, \bibinfo {author} {\bibfnamefont {E.}~\bibnamefont
  {Abrahams}},\ and\ \bibinfo {author} {\bibfnamefont {A.~E.}\ \bibnamefont
  {Ruckenstein}},\ }\bibfield  {title} {\bibinfo {title} {Phenomenology of the
  normal state of {Cu-O} high-temperature superconductors},\ }\href
  {https://doi.org/10.1103/PhysRevLett.63.1996} {\bibfield  {journal} {\bibinfo
   {journal} {Phys. Rev. Lett.}\ }\textbf {\bibinfo {volume} {63}},\ \bibinfo
  {pages} {1996} (\bibinfo {year} {1989})}\BibitemShut {NoStop}%
\bibitem [{\citenamefont {Mackenzie}\ \emph {et~al.}(1996)\citenamefont
  {Mackenzie}, \citenamefont {Julian}, \citenamefont {Sinclair},\ and\
  \citenamefont {Lin}}]{Mackenzie1996}%
  \BibitemOpen
  \bibfield  {author} {\bibinfo {author} {\bibfnamefont {A.~P.}\ \bibnamefont
  {Mackenzie}}, \bibinfo {author} {\bibfnamefont {S.~R.}\ \bibnamefont
  {Julian}}, \bibinfo {author} {\bibfnamefont {D.~C.}\ \bibnamefont
  {Sinclair}},\ and\ \bibinfo {author} {\bibfnamefont {C.~T.}\ \bibnamefont
  {Lin}},\ }\bibfield  {title} {\bibinfo {title} {Normal-state magnetotransport
  in superconducting {Tl$_2$Ba$_2$CuO$_{6+\delta}$} to millikelvin
  temperatures},\ }\href {https://doi.org/10.1103/PhysRevB.53.5848} {\bibfield
  {journal} {\bibinfo  {journal} {Phys. Rev. B}\ }\textbf {\bibinfo {volume}
  {53}},\ \bibinfo {pages} {5848} (\bibinfo {year} {1996})}\BibitemShut
  {NoStop}%
\bibitem [{\citenamefont {Wu}\ \emph {et~al.}(2019)\citenamefont {Wu},
  \citenamefont {Hwang},\ and\ \citenamefont
  {Das~Sarma}}]{WuHwangDasSarma2019}%
  \BibitemOpen
  \bibfield  {author} {\bibinfo {author} {\bibfnamefont {F.}~\bibnamefont
  {Wu}}, \bibinfo {author} {\bibfnamefont {E.}~\bibnamefont {Hwang}},\ and\
  \bibinfo {author} {\bibfnamefont {S.}~\bibnamefont {Das~Sarma}},\ }\bibfield
  {title} {\bibinfo {title} {Phonon-induced giant linear-in-{$T$} resistivity
  in magic angle twisted bilayer graphene: Ordinary strangeness and exotic
  superconductivity},\ }\href {https://doi.org/10.1103/PhysRevB.99.165112}
  {\bibfield  {journal} {\bibinfo  {journal} {Phys. Rev. B}\ }\textbf {\bibinfo
  {volume} {99}},\ \bibinfo {pages} {165112} (\bibinfo {year}
  {2019})}\BibitemShut {NoStop}%
\bibitem [{\citenamefont {Ochoa}\ and\ \citenamefont
  {Fernandes}(2023)}]{OchoaFernandes2023}%
  \BibitemOpen
  \bibfield  {author} {\bibinfo {author} {\bibfnamefont {H.}~\bibnamefont
  {Ochoa}}\ and\ \bibinfo {author} {\bibfnamefont {R.~M.}\ \bibnamefont
  {Fernandes}},\ }\bibfield  {title} {\bibinfo {title} {Extended
  linear-in-{$T$} resistivity due to electron-phason scattering in moir{\'e}
  superlattices},\ }\href {https://doi.org/10.1103/PhysRevB.108.075168}
  {\bibfield  {journal} {\bibinfo  {journal} {Phys. Rev. B}\ }\textbf {\bibinfo
  {volume} {108}},\ \bibinfo {pages} {075168} (\bibinfo {year}
  {2023})}\BibitemShut {NoStop}%
\bibitem [{\citenamefont {Zeller}\ and\ \citenamefont
  {Pohl}(1971)}]{ZellerPohl1971}%
  \BibitemOpen
  \bibfield  {author} {\bibinfo {author} {\bibfnamefont {R.~C.}\ \bibnamefont
  {Zeller}}\ and\ \bibinfo {author} {\bibfnamefont {R.~O.}\ \bibnamefont
  {Pohl}},\ }\bibfield  {title} {\bibinfo {title} {Thermal conductivity and
  specific heat of noncrystalline solids},\ }\href
  {https://doi.org/10.1103/PhysRevB.4.2029} {\bibfield  {journal} {\bibinfo
  {journal} {Phys. Rev. B}\ }\textbf {\bibinfo {volume} {4}},\ \bibinfo {pages}
  {2029} (\bibinfo {year} {1971})}\BibitemShut {NoStop}%
\bibitem [{\citenamefont {Pavarini}\ \emph {et~al.}(2001)\citenamefont
  {Pavarini}, \citenamefont {Dasgupta}, \citenamefont {Saha-Dasgupta},
  \citenamefont {Jepsen},\ and\ \citenamefont {Andersen}}]{Pavarini2001}%
  \BibitemOpen
  \bibfield  {author} {\bibinfo {author} {\bibfnamefont {E.}~\bibnamefont
  {Pavarini}}, \bibinfo {author} {\bibfnamefont {I.}~\bibnamefont {Dasgupta}},
  \bibinfo {author} {\bibfnamefont {T.}~\bibnamefont {Saha-Dasgupta}}, \bibinfo
  {author} {\bibfnamefont {O.}~\bibnamefont {Jepsen}},\ and\ \bibinfo {author}
  {\bibfnamefont {O.~K.}\ \bibnamefont {Andersen}},\ }\bibfield  {title}
  {\bibinfo {title} {Band-structure trend in hole-doped cuprates and
  correlation with {$T_{c\,\max}$}},\ }\href
  {https://doi.org/10.1103/PhysRevLett.87.047003} {\bibfield  {journal}
  {\bibinfo  {journal} {Phys. Rev. Lett.}\ }\textbf {\bibinfo {volume} {87}},\
  \bibinfo {pages} {047003} (\bibinfo {year} {2001})}\BibitemShut {NoStop}%
\bibitem [{\citenamefont {Markiewicz}\ \emph {et~al.}(2005)\citenamefont
  {Markiewicz}, \citenamefont {Sahrakorpi}, \citenamefont {Lindroos},
  \citenamefont {Lin},\ and\ \citenamefont {Bansil}}]{Markiewicz2005}%
  \BibitemOpen
  \bibfield  {author} {\bibinfo {author} {\bibfnamefont {R.~S.}\ \bibnamefont
  {Markiewicz}}, \bibinfo {author} {\bibfnamefont {S.}~\bibnamefont
  {Sahrakorpi}}, \bibinfo {author} {\bibfnamefont {M.}~\bibnamefont
  {Lindroos}}, \bibinfo {author} {\bibfnamefont {H.}~\bibnamefont {Lin}},\ and\
  \bibinfo {author} {\bibfnamefont {A.}~\bibnamefont {Bansil}},\ }\bibfield
  {title} {\bibinfo {title} {One-band tight-binding model parametrization of
  the high-{$T_c$} cuprates including the effect of {$k_z$} dispersion},\
  }\href {https://doi.org/10.1103/PhysRevB.72.054519} {\bibfield  {journal}
  {\bibinfo  {journal} {Phys. Rev. B}\ }\textbf {\bibinfo {volume} {72}},\
  \bibinfo {pages} {054519} (\bibinfo {year} {2005})}\BibitemShut {NoStop}%
\bibitem [{\citenamefont {Coldea}\ \emph {et~al.}(2001)\citenamefont {Coldea},
  \citenamefont {Hayden}, \citenamefont {Aeppli}, \citenamefont {Perring},
  \citenamefont {Frost}, \citenamefont {Mason}, \citenamefont {Cheong},\ and\
  \citenamefont {Fisk}}]{Coldea2001}%
  \BibitemOpen
  \bibfield  {author} {\bibinfo {author} {\bibfnamefont {R.}~\bibnamefont
  {Coldea}}, \bibinfo {author} {\bibfnamefont {S.~M.}\ \bibnamefont {Hayden}},
  \bibinfo {author} {\bibfnamefont {G.}~\bibnamefont {Aeppli}}, \bibinfo
  {author} {\bibfnamefont {T.~G.}\ \bibnamefont {Perring}}, \bibinfo {author}
  {\bibfnamefont {C.~D.}\ \bibnamefont {Frost}}, \bibinfo {author}
  {\bibfnamefont {T.~E.}\ \bibnamefont {Mason}}, \bibinfo {author}
  {\bibfnamefont {S.-W.}\ \bibnamefont {Cheong}},\ and\ \bibinfo {author}
  {\bibfnamefont {Z.}~\bibnamefont {Fisk}},\ }\bibfield  {title} {\bibinfo
  {title} {Spin waves and electronic interactions in {La$_2$CuO$_4$}},\ }\href
  {https://doi.org/10.1103/PhysRevLett.86.5377} {\bibfield  {journal} {\bibinfo
   {journal} {Phys. Rev. Lett.}\ }\textbf {\bibinfo {volume} {86}},\ \bibinfo
  {pages} {5377} (\bibinfo {year} {2001})}\BibitemShut {NoStop}%
\bibitem [{\citenamefont {Yamada}\ \emph {et~al.}(1998)\citenamefont {Yamada},
  \citenamefont {Lee}, \citenamefont {Kurahashi}, \citenamefont {Wada},
  \citenamefont {Wakimoto}, \citenamefont {Ueki}, \citenamefont {Kimura},
  \citenamefont {Endoh}, \citenamefont {Hosoya}, \citenamefont {Shirane},
  \citenamefont {Birgeneau}, \citenamefont {Greven}, \citenamefont {Kastner},\
  and\ \citenamefont {Kim}}]{Yamada1998}%
  \BibitemOpen
  \bibfield  {author} {\bibinfo {author} {\bibfnamefont {K.}~\bibnamefont
  {Yamada}}, \bibinfo {author} {\bibfnamefont {C.~H.}\ \bibnamefont {Lee}},
  \bibinfo {author} {\bibfnamefont {K.}~\bibnamefont {Kurahashi}}, \bibinfo
  {author} {\bibfnamefont {J.}~\bibnamefont {Wada}}, \bibinfo {author}
  {\bibfnamefont {S.}~\bibnamefont {Wakimoto}}, \bibinfo {author}
  {\bibfnamefont {S.}~\bibnamefont {Ueki}}, \bibinfo {author} {\bibfnamefont
  {H.}~\bibnamefont {Kimura}}, \bibinfo {author} {\bibfnamefont
  {Y.}~\bibnamefont {Endoh}}, \bibinfo {author} {\bibfnamefont
  {S.}~\bibnamefont {Hosoya}}, \bibinfo {author} {\bibfnamefont
  {G.}~\bibnamefont {Shirane}}, \bibinfo {author} {\bibfnamefont {R.~J.}\
  \bibnamefont {Birgeneau}}, \bibinfo {author} {\bibfnamefont {M.}~\bibnamefont
  {Greven}}, \bibinfo {author} {\bibfnamefont {M.~A.}\ \bibnamefont
  {Kastner}},\ and\ \bibinfo {author} {\bibfnamefont {Y.~J.}\ \bibnamefont
  {Kim}},\ }\bibfield  {title} {\bibinfo {title} {Doping dependence of the
  spatially modulated dynamical spin correlations and the
  superconducting-transition temperature in {La$_{2-x}$Sr$_x$CuO$_4$}},\ }\href
  {https://doi.org/10.1103/PhysRevB.57.6165} {\bibfield  {journal} {\bibinfo
  {journal} {Phys. Rev. B}\ }\textbf {\bibinfo {volume} {57}},\ \bibinfo
  {pages} {6165} (\bibinfo {year} {1998})}\BibitemShut {NoStop}%
\bibitem [{\citenamefont {Norman}\ \emph {et~al.}(1998)\citenamefont {Norman},
  \citenamefont {Ding}, \citenamefont {Randeria}, \citenamefont {Campuzano},
  \citenamefont {Yokoya}, \citenamefont {Takeuchi}, \citenamefont {Takahashi},
  \citenamefont {Mochiku}, \citenamefont {Kadowaki}, \citenamefont
  {Guptasarma},\ and\ \citenamefont {Hinks}}]{Norman1998}%
  \BibitemOpen
  \bibfield  {author} {\bibinfo {author} {\bibfnamefont {M.~R.}\ \bibnamefont
  {Norman}}, \bibinfo {author} {\bibfnamefont {H.}~\bibnamefont {Ding}},
  \bibinfo {author} {\bibfnamefont {M.}~\bibnamefont {Randeria}}, \bibinfo
  {author} {\bibfnamefont {J.~C.}\ \bibnamefont {Campuzano}}, \bibinfo {author}
  {\bibfnamefont {T.}~\bibnamefont {Yokoya}}, \bibinfo {author} {\bibfnamefont
  {T.}~\bibnamefont {Takeuchi}}, \bibinfo {author} {\bibfnamefont
  {T.}~\bibnamefont {Takahashi}}, \bibinfo {author} {\bibfnamefont
  {T.}~\bibnamefont {Mochiku}}, \bibinfo {author} {\bibfnamefont
  {K.}~\bibnamefont {Kadowaki}}, \bibinfo {author} {\bibfnamefont
  {P.}~\bibnamefont {Guptasarma}},\ and\ \bibinfo {author} {\bibfnamefont
  {D.~G.}\ \bibnamefont {Hinks}},\ }\bibfield  {title} {\bibinfo {title}
  {Destruction of the {F}ermi surface in underdoped high-{$T_c$}
  superconductors},\ }\href {https://doi.org/10.1038/32366} {\bibfield
  {journal} {\bibinfo  {journal} {Nature}\ }\textbf {\bibinfo {volume} {392}},\
  \bibinfo {pages} {157} (\bibinfo {year} {1998})}\BibitemShut {NoStop}%
\bibitem [{\citenamefont {Kanigel}\ \emph {et~al.}(2006)\citenamefont
  {Kanigel}, \citenamefont {Norman}, \citenamefont {Randeria}, \citenamefont
  {Chatterjee}, \citenamefont {Souma}, \citenamefont {Kaminski}, \citenamefont
  {Fretwell}, \citenamefont {Rosenkranz}, \citenamefont {Shi}, \citenamefont
  {Sato}, \citenamefont {Takahashi}, \citenamefont {Li}, \citenamefont {Raffy},
  \citenamefont {Kadowaki}, \citenamefont {Hinks}, \citenamefont {Ozyuzer},\
  and\ \citenamefont {Campuzano}}]{Kanigel2006}%
  \BibitemOpen
  \bibfield  {author} {\bibinfo {author} {\bibfnamefont {A.}~\bibnamefont
  {Kanigel}}, \bibinfo {author} {\bibfnamefont {M.~R.}\ \bibnamefont {Norman}},
  \bibinfo {author} {\bibfnamefont {M.}~\bibnamefont {Randeria}}, \bibinfo
  {author} {\bibfnamefont {U.}~\bibnamefont {Chatterjee}}, \bibinfo {author}
  {\bibfnamefont {S.}~\bibnamefont {Souma}}, \bibinfo {author} {\bibfnamefont
  {A.}~\bibnamefont {Kaminski}}, \bibinfo {author} {\bibfnamefont {H.~M.}\
  \bibnamefont {Fretwell}}, \bibinfo {author} {\bibfnamefont {S.}~\bibnamefont
  {Rosenkranz}}, \bibinfo {author} {\bibfnamefont {M.}~\bibnamefont {Shi}},
  \bibinfo {author} {\bibfnamefont {T.}~\bibnamefont {Sato}}, \bibinfo {author}
  {\bibfnamefont {T.}~\bibnamefont {Takahashi}}, \bibinfo {author}
  {\bibfnamefont {Z.~Z.}\ \bibnamefont {Li}}, \bibinfo {author} {\bibfnamefont
  {H.}~\bibnamefont {Raffy}}, \bibinfo {author} {\bibfnamefont
  {K.}~\bibnamefont {Kadowaki}}, \bibinfo {author} {\bibfnamefont
  {D.}~\bibnamefont {Hinks}}, \bibinfo {author} {\bibfnamefont
  {L.}~\bibnamefont {Ozyuzer}},\ and\ \bibinfo {author} {\bibfnamefont {J.~C.}\
  \bibnamefont {Campuzano}},\ }\bibfield  {title} {\bibinfo {title} {Evolution
  of the pseudogap from {F}ermi arcs to the nodal liquid},\ }\href
  {https://doi.org/10.1038/nphys334} {\bibfield  {journal} {\bibinfo  {journal}
  {Nat. Phys.}\ }\textbf {\bibinfo {volume} {2}},\ \bibinfo {pages} {447}
  (\bibinfo {year} {2006})}\BibitemShut {NoStop}%
\bibitem [{\citenamefont {Yang}\ \emph {et~al.}(2006)\citenamefont {Yang},
  \citenamefont {Rice},\ and\ \citenamefont {Zhang}}]{Yang2006}%
  \BibitemOpen
  \bibfield  {author} {\bibinfo {author} {\bibfnamefont {K.-Y.}\ \bibnamefont
  {Yang}}, \bibinfo {author} {\bibfnamefont {T.~M.}\ \bibnamefont {Rice}},\
  and\ \bibinfo {author} {\bibfnamefont {F.-C.}\ \bibnamefont {Zhang}},\
  }\bibfield  {title} {\bibinfo {title} {Phenomenological theory of the
  pseudogap state},\ }\href {https://doi.org/10.1103/PhysRevB.73.174501}
  {\bibfield  {journal} {\bibinfo  {journal} {Phys. Rev. B}\ }\textbf {\bibinfo
  {volume} {73}},\ \bibinfo {pages} {174501} (\bibinfo {year}
  {2006})}\BibitemShut {NoStop}%
\bibitem [{\citenamefont {Larkin}\ and\ \citenamefont
  {Ovchinnikov}(1979)}]{LarkinOvchinnikov1979}%
  \BibitemOpen
  \bibfield  {author} {\bibinfo {author} {\bibfnamefont {A.~I.}\ \bibnamefont
  {Larkin}}\ and\ \bibinfo {author} {\bibfnamefont {Y.~N.}\ \bibnamefont
  {Ovchinnikov}},\ }\bibfield  {title} {\bibinfo {title} {Pinning in type {II}
  superconductors},\ }\href {https://doi.org/10.1007/BF00117160} {\bibfield
  {journal} {\bibinfo  {journal} {J. Low Temp. Phys.}\ }\textbf {\bibinfo
  {volume} {34}},\ \bibinfo {pages} {409} (\bibinfo {year} {1979})}\BibitemShut
  {NoStop}%
\bibitem [{\citenamefont {Kane}\ \emph {et~al.}(1989)\citenamefont {Kane},
  \citenamefont {Lee},\ and\ \citenamefont {Read}}]{KaneLeeRead1989}%
  \BibitemOpen
  \bibfield  {author} {\bibinfo {author} {\bibfnamefont {C.~L.}\ \bibnamefont
  {Kane}}, \bibinfo {author} {\bibfnamefont {P.~A.}\ \bibnamefont {Lee}},\ and\
  \bibinfo {author} {\bibfnamefont {N.}~\bibnamefont {Read}},\ }\bibfield
  {title} {\bibinfo {title} {Motion of a single hole in a quantum
  antiferromagnet},\ }\href {https://doi.org/10.1103/PhysRevB.39.6880}
  {\bibfield  {journal} {\bibinfo  {journal} {Phys. Rev. B}\ }\textbf {\bibinfo
  {volume} {39}},\ \bibinfo {pages} {6880} (\bibinfo {year}
  {1989})}\BibitemShut {NoStop}%
\bibitem [{\citenamefont {Mart{\'\i}nez}\ and\ \citenamefont
  {Horsch}(1991)}]{MartinezHorsch1991}%
  \BibitemOpen
  \bibfield  {author} {\bibinfo {author} {\bibfnamefont {G.}~\bibnamefont
  {Mart{\'\i}nez}}\ and\ \bibinfo {author} {\bibfnamefont {P.}~\bibnamefont
  {Horsch}},\ }\bibfield  {title} {\bibinfo {title} {Spin polarons in the
  {$t$-$J$} model},\ }\href {https://doi.org/10.1103/PhysRevB.44.317}
  {\bibfield  {journal} {\bibinfo  {journal} {Phys. Rev. B}\ }\textbf {\bibinfo
  {volume} {44}},\ \bibinfo {pages} {317} (\bibinfo {year} {1991})}\BibitemShut
  {NoStop}%
\bibitem [{\citenamefont {Mishchenko}\ and\ \citenamefont
  {Nagaosa}(2004)}]{Mishchenko2004}%
  \BibitemOpen
  \bibfield  {author} {\bibinfo {author} {\bibfnamefont {A.~S.}\ \bibnamefont
  {Mishchenko}}\ and\ \bibinfo {author} {\bibfnamefont {N.}~\bibnamefont
  {Nagaosa}},\ }\bibfield  {title} {\bibinfo {title} {Electron-phonon coupling
  and a polaron in the {$t$-$J$} model: From the weak to the strong coupling
  regime},\ }\href {https://doi.org/10.1103/PhysRevLett.93.036402} {\bibfield
  {journal} {\bibinfo  {journal} {Phys. Rev. Lett.}\ }\textbf {\bibinfo
  {volume} {93}},\ \bibinfo {pages} {036402} (\bibinfo {year}
  {2004})}\BibitemShut {NoStop}%
\bibitem [{\citenamefont {Reagor}\ \emph {et~al.}(1989)\citenamefont {Reagor},
  \citenamefont {Ahrens}, \citenamefont {Cheong}, \citenamefont {Migliori},\
  and\ \citenamefont {Fisk}}]{Reagor1989}%
  \BibitemOpen
  \bibfield  {author} {\bibinfo {author} {\bibfnamefont {D.}~\bibnamefont
  {Reagor}}, \bibinfo {author} {\bibfnamefont {E.}~\bibnamefont {Ahrens}},
  \bibinfo {author} {\bibfnamefont {S.-W.}\ \bibnamefont {Cheong}}, \bibinfo
  {author} {\bibfnamefont {A.}~\bibnamefont {Migliori}},\ and\ \bibinfo
  {author} {\bibfnamefont {Z.}~\bibnamefont {Fisk}},\ }\bibfield  {title}
  {\bibinfo {title} {Large dielectric constants and massive carriers in
  {La$_2$CuO$_4$}},\ }\href {https://doi.org/10.1103/PhysRevLett.62.2048}
  {\bibfield  {journal} {\bibinfo  {journal} {Phys. Rev. Lett.}\ }\textbf
  {\bibinfo {volume} {62}},\ \bibinfo {pages} {2048} (\bibinfo {year}
  {1989})}\BibitemShut {NoStop}%
\bibitem [{\citenamefont {Chen}\ \emph {et~al.}(1991)\citenamefont {Chen},
  \citenamefont {Birgeneau}, \citenamefont {Kastner}, \citenamefont {Preyer},\
  and\ \citenamefont {Thio}}]{Chen1991}%
  \BibitemOpen
  \bibfield  {author} {\bibinfo {author} {\bibfnamefont {C.~Y.}\ \bibnamefont
  {Chen}}, \bibinfo {author} {\bibfnamefont {R.~J.}\ \bibnamefont {Birgeneau}},
  \bibinfo {author} {\bibfnamefont {M.~A.}\ \bibnamefont {Kastner}}, \bibinfo
  {author} {\bibfnamefont {N.~W.}\ \bibnamefont {Preyer}},\ and\ \bibinfo
  {author} {\bibfnamefont {T.}~\bibnamefont {Thio}},\ }\bibfield  {title}
  {\bibinfo {title} {Frequency and magnetic-field dependence of the dielectric
  constant and conductivity of {La$_2$CuO$_{4+y}$}},\ }\href
  {https://doi.org/10.1103/PhysRevB.43.392} {\bibfield  {journal} {\bibinfo
  {journal} {Phys. Rev. B}\ }\textbf {\bibinfo {volume} {43}},\ \bibinfo
  {pages} {392} (\bibinfo {year} {1991})}\BibitemShut {NoStop}%
\bibitem [{\citenamefont {Stern}(1967)}]{Stern1967}%
  \BibitemOpen
  \bibfield  {author} {\bibinfo {author} {\bibfnamefont {F.}~\bibnamefont
  {Stern}},\ }\bibfield  {title} {\bibinfo {title} {Polarizability of a
  two-dimensional electron gas},\ }\href
  {https://doi.org/10.1103/PhysRevLett.18.546} {\bibfield  {journal} {\bibinfo
  {journal} {Phys. Rev. Lett.}\ }\textbf {\bibinfo {volume} {18}},\ \bibinfo
  {pages} {546} (\bibinfo {year} {1967})}\BibitemShut {NoStop}%
\bibitem [{\citenamefont {Barahona}(1982)}]{Barahona1982}%
  \BibitemOpen
  \bibfield  {author} {\bibinfo {author} {\bibfnamefont {F.}~\bibnamefont
  {Barahona}},\ }\bibfield  {title} {\bibinfo {title} {On the computational
  complexity of {I}sing spin glass models},\ }\href
  {https://doi.org/10.1088/0305-4470/15/10/028} {\bibfield  {journal} {\bibinfo
   {journal} {J. Phys. A: Math. Gen.}\ }\textbf {\bibinfo {volume} {15}},\
  \bibinfo {pages} {3241} (\bibinfo {year} {1982})}\BibitemShut {NoStop}%
\bibitem [{\citenamefont {Pohl}\ \emph {et~al.}(2002)\citenamefont {Pohl},
  \citenamefont {Liu},\ and\ \citenamefont {Thompson}}]{Pohl2002}%
  \BibitemOpen
  \bibfield  {author} {\bibinfo {author} {\bibfnamefont {R.~O.}\ \bibnamefont
  {Pohl}}, \bibinfo {author} {\bibfnamefont {X.}~\bibnamefont {Liu}},\ and\
  \bibinfo {author} {\bibfnamefont {E.}~\bibnamefont {Thompson}},\ }\bibfield
  {title} {\bibinfo {title} {Low-temperature thermal conductivity and acoustic
  attenuation in amorphous solids},\ }\href
  {https://doi.org/10.1103/RevModPhys.74.991} {\bibfield  {journal} {\bibinfo
  {journal} {Rev. Mod. Phys.}\ }\textbf {\bibinfo {volume} {74}},\ \bibinfo
  {pages} {991} (\bibinfo {year} {2002})}\BibitemShut {NoStop}%
\bibitem [{\citenamefont {Leggett}\ and\ \citenamefont
  {Vural}(2013)}]{LeggettVural2013}%
  \BibitemOpen
  \bibfield  {author} {\bibinfo {author} {\bibfnamefont {A.~J.}\ \bibnamefont
  {Leggett}}\ and\ \bibinfo {author} {\bibfnamefont {D.~C.}\ \bibnamefont
  {Vural}},\ }\bibfield  {title} {\bibinfo {title} {``{T}unneling two-level
  systems'' model of the low-temperature properties of glasses: Are
  ``smoking-gun'' tests possible?},\ }\href {https://doi.org/10.1021/jp402222g}
  {\bibfield  {journal} {\bibinfo  {journal} {J. Phys. Chem. B}\ }\textbf
  {\bibinfo {volume} {117}},\ \bibinfo {pages} {12966} (\bibinfo {year}
  {2013})}\BibitemShut {NoStop}%
\bibitem [{\citenamefont {Kivelson}\ \emph {et~al.}(2003)\citenamefont
  {Kivelson}, \citenamefont {Bindloss}, \citenamefont {Fradkin}, \citenamefont
  {Oganesyan}, \citenamefont {Tranquada}, \citenamefont {Kapitulnik},\ and\
  \citenamefont {Howald}}]{Kivelson2003}%
  \BibitemOpen
  \bibfield  {author} {\bibinfo {author} {\bibfnamefont {S.~A.}\ \bibnamefont
  {Kivelson}}, \bibinfo {author} {\bibfnamefont {I.~P.}\ \bibnamefont
  {Bindloss}}, \bibinfo {author} {\bibfnamefont {E.}~\bibnamefont {Fradkin}},
  \bibinfo {author} {\bibfnamefont {V.}~\bibnamefont {Oganesyan}}, \bibinfo
  {author} {\bibfnamefont {J.~M.}\ \bibnamefont {Tranquada}}, \bibinfo {author}
  {\bibfnamefont {A.}~\bibnamefont {Kapitulnik}},\ and\ \bibinfo {author}
  {\bibfnamefont {C.}~\bibnamefont {Howald}},\ }\bibfield  {title} {\bibinfo
  {title} {How to detect fluctuating stripes in the high-temperature
  superconductors},\ }\href {https://doi.org/10.1103/RevModPhys.75.1201}
  {\bibfield  {journal} {\bibinfo  {journal} {Rev. Mod. Phys.}\ }\textbf
  {\bibinfo {volume} {75}},\ \bibinfo {pages} {1201} (\bibinfo {year}
  {2003})}\BibitemShut {NoStop}%
\bibitem [{\citenamefont {Mitchell}\ \emph {et~al.}(2012)\citenamefont
  {Mitchell}, \citenamefont {Gangopadhyay}, \citenamefont {Galitski},\ and\
  \citenamefont {M{\"u}ller}}]{Mitchell2012}%
  \BibitemOpen
  \bibfield  {author} {\bibinfo {author} {\bibfnamefont {J.}~\bibnamefont
  {Mitchell}}, \bibinfo {author} {\bibfnamefont {A.}~\bibnamefont
  {Gangopadhyay}}, \bibinfo {author} {\bibfnamefont {V.}~\bibnamefont
  {Galitski}},\ and\ \bibinfo {author} {\bibfnamefont {M.}~\bibnamefont
  {M{\"u}ller}},\ }\bibfield  {title} {\bibinfo {title} {Two-component
  {C}oulomb glass in insulators with a local attraction},\ }\href
  {https://doi.org/10.1103/PhysRevB.85.195141} {\bibfield  {journal} {\bibinfo
  {journal} {Phys. Rev. B}\ }\textbf {\bibinfo {volume} {85}},\ \bibinfo
  {pages} {195141} (\bibinfo {year} {2012})}\BibitemShut {NoStop}%
\bibitem [{\citenamefont {Efros}\ and\ \citenamefont
  {Shklovskii}(1975)}]{EfrosShklovskii1975}%
  \BibitemOpen
  \bibfield  {author} {\bibinfo {author} {\bibfnamefont {A.~L.}\ \bibnamefont
  {Efros}}\ and\ \bibinfo {author} {\bibfnamefont {B.~I.}\ \bibnamefont
  {Shklovskii}},\ }\bibfield  {title} {\bibinfo {title} {Coulomb gap and low
  temperature conductivity of disordered systems},\ }\href
  {https://doi.org/10.1088/0022-3719/8/4/003} {\bibfield  {journal} {\bibinfo
  {journal} {J. Phys. C: Solid State Phys.}\ }\textbf {\bibinfo {volume} {8}},\
  \bibinfo {pages} {L49} (\bibinfo {year} {1975})}\BibitemShut {NoStop}%
\bibitem [{\citenamefont {Baranovskii}\ \emph {et~al.}(1980)\citenamefont
  {Baranovskii}, \citenamefont {Shklovskii},\ and\ \citenamefont
  {Efros}}]{Baranovskii1980}%
  \BibitemOpen
  \bibfield  {author} {\bibinfo {author} {\bibfnamefont {S.~D.}\ \bibnamefont
  {Baranovskii}}, \bibinfo {author} {\bibfnamefont {B.~I.}\ \bibnamefont
  {Shklovskii}},\ and\ \bibinfo {author} {\bibfnamefont {A.~L.}\ \bibnamefont
  {Efros}},\ }\bibfield  {title} {\bibinfo {title} {Elementary excitations in
  disordered systems with localized electrons},\ }\href
  {http://www.jetp.ras.ru/cgi-bin/e/index/e/51/1/p199?a=list} {\bibfield
  {journal} {\bibinfo  {journal} {Sov. Phys. JETP}\ }\textbf {\bibinfo {volume}
  {51}},\ \bibinfo {pages} {199} (\bibinfo {year} {1980})},\ \bibinfo {note}
  {[Zh. Eksp. Teor. Fiz. \textbf{78}, 395 (1980)]}\BibitemShut {NoStop}%
\bibitem [{\citenamefont {Anderson}(1961)}]{Anderson1961}%
  \BibitemOpen
  \bibfield  {author} {\bibinfo {author} {\bibfnamefont {P.~W.}\ \bibnamefont
  {Anderson}},\ }\bibfield  {title} {\bibinfo {title} {Localized magnetic
  states in metals},\ }\href {https://doi.org/10.1103/PhysRev.124.41}
  {\bibfield  {journal} {\bibinfo  {journal} {Phys. Rev.}\ }\textbf {\bibinfo
  {volume} {124}},\ \bibinfo {pages} {41} (\bibinfo {year} {1961})}\BibitemShut
  {NoStop}%
\bibitem [{\citenamefont {Michon}\ \emph {et~al.}(2019)\citenamefont {Michon},
  \citenamefont {Girod}, \citenamefont {Badoux}, \citenamefont {Ka{\v c}mar{\v
  c}{\'\i}k}, \citenamefont {Ma}, \citenamefont {Dragomir}, \citenamefont
  {Dabkowska}, \citenamefont {Gaulin}, \citenamefont {Zhou}, \citenamefont
  {Pyon}, \citenamefont {Takayama}, \citenamefont {Takagi}, \citenamefont
  {Verret}, \citenamefont {Doiron-Leyraud}, \citenamefont {Marcenat},
  \citenamefont {Taillefer},\ and\ \citenamefont {Klein}}]{Michon2019}%
  \BibitemOpen
  \bibfield  {author} {\bibinfo {author} {\bibfnamefont {B.}~\bibnamefont
  {Michon}}, \bibinfo {author} {\bibfnamefont {C.}~\bibnamefont {Girod}},
  \bibinfo {author} {\bibfnamefont {S.}~\bibnamefont {Badoux}}, \bibinfo
  {author} {\bibfnamefont {J.}~\bibnamefont {Ka{\v c}mar{\v c}{\'\i}k}},
  \bibinfo {author} {\bibfnamefont {Q.}~\bibnamefont {Ma}}, \bibinfo {author}
  {\bibfnamefont {M.}~\bibnamefont {Dragomir}}, \bibinfo {author}
  {\bibfnamefont {H.~A.}\ \bibnamefont {Dabkowska}}, \bibinfo {author}
  {\bibfnamefont {B.~D.}\ \bibnamefont {Gaulin}}, \bibinfo {author}
  {\bibfnamefont {J.-S.}\ \bibnamefont {Zhou}}, \bibinfo {author}
  {\bibfnamefont {S.}~\bibnamefont {Pyon}}, \bibinfo {author} {\bibfnamefont
  {T.}~\bibnamefont {Takayama}}, \bibinfo {author} {\bibfnamefont
  {H.}~\bibnamefont {Takagi}}, \bibinfo {author} {\bibfnamefont
  {S.}~\bibnamefont {Verret}}, \bibinfo {author} {\bibfnamefont
  {N.}~\bibnamefont {Doiron-Leyraud}}, \bibinfo {author} {\bibfnamefont
  {C.}~\bibnamefont {Marcenat}}, \bibinfo {author} {\bibfnamefont
  {L.}~\bibnamefont {Taillefer}},\ and\ \bibinfo {author} {\bibfnamefont
  {T.}~\bibnamefont {Klein}},\ }\bibfield  {title} {\bibinfo {title}
  {Thermodynamic signatures of quantum criticality in cuprate
  superconductors},\ }\href {https://doi.org/10.1038/s41586-019-0932-x}
  {\bibfield  {journal} {\bibinfo  {journal} {Nature}\ }\textbf {\bibinfo
  {volume} {567}},\ \bibinfo {pages} {218} (\bibinfo {year}
  {2019})}\BibitemShut {NoStop}%
\bibitem [{\citenamefont {Girod}\ \emph {et~al.}(2021)\citenamefont {Girod},
  \citenamefont {LeBoeuf}, \citenamefont {Demuer}, \citenamefont {Seyfarth},
  \citenamefont {Imajo}, \citenamefont {Kindo}, \citenamefont {Kohama},
  \citenamefont {Lizaire}, \citenamefont {Legros}, \citenamefont {Gourgout},
  \citenamefont {Takagi}, \citenamefont {Kurosawa}, \citenamefont {Oda},
  \citenamefont {Momono}, \citenamefont {Chang}, \citenamefont {Ono},
  \citenamefont {Zheng}, \citenamefont {Marcenat}, \citenamefont {Taillefer},\
  and\ \citenamefont {Klein}}]{Girod2021}%
  \BibitemOpen
  \bibfield  {author} {\bibinfo {author} {\bibfnamefont {C.}~\bibnamefont
  {Girod}}, \bibinfo {author} {\bibfnamefont {D.}~\bibnamefont {LeBoeuf}},
  \bibinfo {author} {\bibfnamefont {A.}~\bibnamefont {Demuer}}, \bibinfo
  {author} {\bibfnamefont {G.}~\bibnamefont {Seyfarth}}, \bibinfo {author}
  {\bibfnamefont {S.}~\bibnamefont {Imajo}}, \bibinfo {author} {\bibfnamefont
  {K.}~\bibnamefont {Kindo}}, \bibinfo {author} {\bibfnamefont
  {Y.}~\bibnamefont {Kohama}}, \bibinfo {author} {\bibfnamefont
  {M.}~\bibnamefont {Lizaire}}, \bibinfo {author} {\bibfnamefont
  {A.}~\bibnamefont {Legros}}, \bibinfo {author} {\bibfnamefont
  {A.}~\bibnamefont {Gourgout}}, \bibinfo {author} {\bibfnamefont
  {H.}~\bibnamefont {Takagi}}, \bibinfo {author} {\bibfnamefont
  {T.}~\bibnamefont {Kurosawa}}, \bibinfo {author} {\bibfnamefont
  {M.}~\bibnamefont {Oda}}, \bibinfo {author} {\bibfnamefont {N.}~\bibnamefont
  {Momono}}, \bibinfo {author} {\bibfnamefont {J.}~\bibnamefont {Chang}},
  \bibinfo {author} {\bibfnamefont {S.}~\bibnamefont {Ono}}, \bibinfo {author}
  {\bibfnamefont {G.-q.}\ \bibnamefont {Zheng}}, \bibinfo {author}
  {\bibfnamefont {C.}~\bibnamefont {Marcenat}}, \bibinfo {author}
  {\bibfnamefont {L.}~\bibnamefont {Taillefer}},\ and\ \bibinfo {author}
  {\bibfnamefont {T.}~\bibnamefont {Klein}},\ }\bibfield  {title} {\bibinfo
  {title} {Normal state specific heat in the cuprate superconductors
  {La$_{2-x}$Sr$_x$CuO$_4$} and {Bi$_{2+y}$Sr$_{2-x-y}$La$_x$CuO$_{6+\delta}$}
  near the critical point of the pseudogap phase},\ }\href
  {https://doi.org/10.1103/PhysRevB.103.214506} {\bibfield  {journal} {\bibinfo
   {journal} {Phys. Rev. B}\ }\textbf {\bibinfo {volume} {103}},\ \bibinfo
  {pages} {214506} (\bibinfo {year} {2021})}\BibitemShut {NoStop}%
\bibitem [{\citenamefont {Wen}\ \emph {et~al.}(2004)\citenamefont {Wen},
  \citenamefont {Liu}, \citenamefont {Zhou}, \citenamefont {Xiong},
  \citenamefont {Ti}, \citenamefont {Xiang}, \citenamefont {Komiya},
  \citenamefont {Sun},\ and\ \citenamefont {Ando}}]{Wen2004}%
  \BibitemOpen
  \bibfield  {author} {\bibinfo {author} {\bibfnamefont {H.-H.}\ \bibnamefont
  {Wen}}, \bibinfo {author} {\bibfnamefont {Z.-Y.}\ \bibnamefont {Liu}},
  \bibinfo {author} {\bibfnamefont {F.}~\bibnamefont {Zhou}}, \bibinfo {author}
  {\bibfnamefont {J.}~\bibnamefont {Xiong}}, \bibinfo {author} {\bibfnamefont
  {W.}~\bibnamefont {Ti}}, \bibinfo {author} {\bibfnamefont {T.}~\bibnamefont
  {Xiang}}, \bibinfo {author} {\bibfnamefont {S.}~\bibnamefont {Komiya}},
  \bibinfo {author} {\bibfnamefont {X.}~\bibnamefont {Sun}},\ and\ \bibinfo
  {author} {\bibfnamefont {Y.}~\bibnamefont {Ando}},\ }\bibfield  {title}
  {\bibinfo {title} {Electronic specific heat and low-energy quasiparticle
  excitations in the superconducting state of {La$_{2-x}$Sr$_x$CuO$_4$} single
  crystals},\ }\href {https://doi.org/10.1103/PhysRevB.70.214505} {\bibfield
  {journal} {\bibinfo  {journal} {Phys. Rev. B}\ }\textbf {\bibinfo {volume}
  {70}},\ \bibinfo {pages} {214505} (\bibinfo {year} {2004})}\BibitemShut
  {NoStop}%
\bibitem [{\citenamefont {Yu}\ and\ \citenamefont
  {Leggett}(1988)}]{YuLeggett1988}%
  \BibitemOpen
  \bibfield  {author} {\bibinfo {author} {\bibfnamefont {C.~C.}\ \bibnamefont
  {Yu}}\ and\ \bibinfo {author} {\bibfnamefont {A.~J.}\ \bibnamefont
  {Leggett}},\ }\bibfield  {title} {\bibinfo {title} {Low temperature
  properties of amorphous materials: Through a glass darkly},\ }\href
  {https://webapps.ps.uci.edu/~cyu/publications/TLS_AJL.pdf} {\bibfield
  {journal} {\bibinfo  {journal} {Comments Condens. Matter Phys.}\ }\textbf
  {\bibinfo {volume} {14}},\ \bibinfo {pages} {231} (\bibinfo {year}
  {1988})}\BibitemShut {NoStop}%
\bibitem [{\citenamefont {Yu}(1989)}]{Yu1989}%
  \BibitemOpen
  \bibfield  {author} {\bibinfo {author} {\bibfnamefont {C.~C.}\ \bibnamefont
  {Yu}},\ }\bibfield  {title} {\bibinfo {title} {Interacting defect model of
  glasses: Why do phonons go so far?},\ }\href
  {https://doi.org/10.1103/PhysRevLett.63.1160} {\bibfield  {journal} {\bibinfo
   {journal} {Phys. Rev. Lett.}\ }\textbf {\bibinfo {volume} {63}},\ \bibinfo
  {pages} {1160} (\bibinfo {year} {1989})}\BibitemShut {NoStop}%
\bibitem [{\citenamefont {Galitski}\ and\ \citenamefont
  {Larkin}(2002)}]{GalitskiLarkin2002}%
  \BibitemOpen
  \bibfield  {author} {\bibinfo {author} {\bibfnamefont {V.~M.}\ \bibnamefont
  {Galitski}}\ and\ \bibinfo {author} {\bibfnamefont {A.~I.}\ \bibnamefont
  {Larkin}},\ }\bibfield  {title} {\bibinfo {title} {Spin glass versus
  superconductivity},\ }\href {https://doi.org/10.1103/PhysRevB.66.064526}
  {\bibfield  {journal} {\bibinfo  {journal} {Phys. Rev. B}\ }\textbf {\bibinfo
  {volume} {66}},\ \bibinfo {pages} {064526} (\bibinfo {year}
  {2002})}\BibitemShut {NoStop}%
\bibitem [{\citenamefont {Patel}\ \emph {et~al.}(2023)\citenamefont {Patel},
  \citenamefont {Guo}, \citenamefont {Esterlis},\ and\ \citenamefont
  {Sachdev}}]{Patel2023}%
  \BibitemOpen
  \bibfield  {author} {\bibinfo {author} {\bibfnamefont {A.~A.}\ \bibnamefont
  {Patel}}, \bibinfo {author} {\bibfnamefont {H.}~\bibnamefont {Guo}}, \bibinfo
  {author} {\bibfnamefont {I.}~\bibnamefont {Esterlis}},\ and\ \bibinfo
  {author} {\bibfnamefont {S.}~\bibnamefont {Sachdev}},\ }\bibfield  {title}
  {\bibinfo {title} {Universal theory of strange metals from spatially random
  interactions},\ }\href {https://doi.org/10.1126/science.abq6011} {\bibfield
  {journal} {\bibinfo  {journal} {Science}\ }\textbf {\bibinfo {volume}
  {381}},\ \bibinfo {pages} {790} (\bibinfo {year} {2023})}\BibitemShut
  {NoStop}%
\bibitem [{\citenamefont {Dioguardi}\ \emph {et~al.}(2013)\citenamefont
  {Dioguardi}, \citenamefont {Crocker}, \citenamefont {Shockley}, \citenamefont
  {Lin}, \citenamefont {Shirer}, \citenamefont {Nisson}, \citenamefont
  {Lawson}, \citenamefont {apRoberts Warren}, \citenamefont {Canfield},
  \citenamefont {Bud'ko}, \citenamefont {Ran},\ and\ \citenamefont
  {Curro}}]{Dioguardi2013}%
  \BibitemOpen
  \bibfield  {author} {\bibinfo {author} {\bibfnamefont {A.~P.}\ \bibnamefont
  {Dioguardi}}, \bibinfo {author} {\bibfnamefont {J.}~\bibnamefont {Crocker}},
  \bibinfo {author} {\bibfnamefont {A.~C.}\ \bibnamefont {Shockley}}, \bibinfo
  {author} {\bibfnamefont {C.~H.}\ \bibnamefont {Lin}}, \bibinfo {author}
  {\bibfnamefont {K.~R.}\ \bibnamefont {Shirer}}, \bibinfo {author}
  {\bibfnamefont {D.~M.}\ \bibnamefont {Nisson}}, \bibinfo {author}
  {\bibfnamefont {M.~M.}\ \bibnamefont {Lawson}}, \bibinfo {author}
  {\bibfnamefont {N.}~\bibnamefont {apRoberts Warren}}, \bibinfo {author}
  {\bibfnamefont {P.~C.}\ \bibnamefont {Canfield}}, \bibinfo {author}
  {\bibfnamefont {S.~L.}\ \bibnamefont {Bud'ko}}, \bibinfo {author}
  {\bibfnamefont {S.}~\bibnamefont {Ran}},\ and\ \bibinfo {author}
  {\bibfnamefont {N.~J.}\ \bibnamefont {Curro}},\ }\bibfield  {title} {\bibinfo
  {title} {Coexistence of cluster spin glass and superconductivity in
  {Ba(Fe$_{1-x}$Co$_x$)$_2$As$_2$} for $0.060\le x\le 0.071$},\ }\href
  {https://doi.org/10.1103/PhysRevLett.111.207201} {\bibfield  {journal}
  {\bibinfo  {journal} {Phys. Rev. Lett.}\ }\textbf {\bibinfo {volume} {111}},\
  \bibinfo {pages} {207201} (\bibinfo {year} {2013})}\BibitemShut {NoStop}%
\bibitem [{\citenamefont {Lee}\ \emph {et~al.}(2023)\citenamefont {Lee},
  \citenamefont {Wang}, \citenamefont {Osada}, \citenamefont {Goodge},
  \citenamefont {Wang}, \citenamefont {Lee}, \citenamefont {Harvey},
  \citenamefont {Kim}, \citenamefont {Yu}, \citenamefont {Murthy},
  \citenamefont {Raghu}, \citenamefont {Kourkoutis},\ and\ \citenamefont
  {Hwang}}]{Lee2023}%
  \BibitemOpen
  \bibfield  {author} {\bibinfo {author} {\bibfnamefont {K.}~\bibnamefont
  {Lee}}, \bibinfo {author} {\bibfnamefont {B.~Y.}\ \bibnamefont {Wang}},
  \bibinfo {author} {\bibfnamefont {M.}~\bibnamefont {Osada}}, \bibinfo
  {author} {\bibfnamefont {B.~H.}\ \bibnamefont {Goodge}}, \bibinfo {author}
  {\bibfnamefont {T.~C.}\ \bibnamefont {Wang}}, \bibinfo {author}
  {\bibfnamefont {Y.}~\bibnamefont {Lee}}, \bibinfo {author} {\bibfnamefont
  {S.}~\bibnamefont {Harvey}}, \bibinfo {author} {\bibfnamefont {W.~J.}\
  \bibnamefont {Kim}}, \bibinfo {author} {\bibfnamefont {Y.}~\bibnamefont
  {Yu}}, \bibinfo {author} {\bibfnamefont {C.}~\bibnamefont {Murthy}}, \bibinfo
  {author} {\bibfnamefont {S.}~\bibnamefont {Raghu}}, \bibinfo {author}
  {\bibfnamefont {L.~F.}\ \bibnamefont {Kourkoutis}},\ and\ \bibinfo {author}
  {\bibfnamefont {H.~Y.}\ \bibnamefont {Hwang}},\ }\bibfield  {title} {\bibinfo
  {title} {Linear-in-temperature resistivity for optimally superconducting
  {(Nd,Sr)NiO$_2$}},\ }\href {https://doi.org/10.1038/s41586-023-06129-x}
  {\bibfield  {journal} {\bibinfo  {journal} {Nature}\ }\textbf {\bibinfo
  {volume} {619}},\ \bibinfo {pages} {288} (\bibinfo {year}
  {2023})}\BibitemShut {NoStop}%
\bibitem [{\citenamefont {Fujita}\ \emph {et~al.}(2005)\citenamefont {Fujita},
  \citenamefont {Noda}, \citenamefont {Kojima}, \citenamefont {Eisaki},\ and\
  \citenamefont {Uchida}}]{Fujita2005}%
  \BibitemOpen
  \bibfield  {author} {\bibinfo {author} {\bibfnamefont {K.}~\bibnamefont
  {Fujita}}, \bibinfo {author} {\bibfnamefont {T.}~\bibnamefont {Noda}},
  \bibinfo {author} {\bibfnamefont {K.~M.}\ \bibnamefont {Kojima}}, \bibinfo
  {author} {\bibfnamefont {H.}~\bibnamefont {Eisaki}},\ and\ \bibinfo {author}
  {\bibfnamefont {S.}~\bibnamefont {Uchida}},\ }\bibfield  {title} {\bibinfo
  {title} {Effect of disorder outside the {CuO$_2$} planes on {$T_c$} of copper
  oxide superconductors},\ }\href
  {https://doi.org/10.1103/PhysRevLett.95.097006} {\bibfield  {journal}
  {\bibinfo  {journal} {Phys. Rev. Lett.}\ }\textbf {\bibinfo {volume} {95}},\
  \bibinfo {pages} {097006} (\bibinfo {year} {2005})}\BibitemShut {NoStop}%
\bibitem [{\citenamefont {Gozar}\ \emph {et~al.}(2008)\citenamefont {Gozar},
  \citenamefont {Logvenov}, \citenamefont {Fitting~Kourkoutis}, \citenamefont
  {Bollinger}, \citenamefont {Giannuzzi}, \citenamefont {Muller},\ and\
  \citenamefont {Bozovic}}]{Gozar2008}%
  \BibitemOpen
  \bibfield  {author} {\bibinfo {author} {\bibfnamefont {A.}~\bibnamefont
  {Gozar}}, \bibinfo {author} {\bibfnamefont {G.}~\bibnamefont {Logvenov}},
  \bibinfo {author} {\bibfnamefont {L.}~\bibnamefont {Fitting~Kourkoutis}},
  \bibinfo {author} {\bibfnamefont {A.~T.}\ \bibnamefont {Bollinger}}, \bibinfo
  {author} {\bibfnamefont {L.~A.}\ \bibnamefont {Giannuzzi}}, \bibinfo {author}
  {\bibfnamefont {D.~A.}\ \bibnamefont {Muller}},\ and\ \bibinfo {author}
  {\bibfnamefont {I.}~\bibnamefont {Bozovic}},\ }\bibfield  {title} {\bibinfo
  {title} {High-temperature interface superconductivity between metallic and
  insulating copper oxides},\ }\href {https://doi.org/10.1038/nature07293}
  {\bibfield  {journal} {\bibinfo  {journal} {Nature}\ }\textbf {\bibinfo
  {volume} {455}},\ \bibinfo {pages} {782} (\bibinfo {year}
  {2008})}\BibitemShut {NoStop}%
\bibitem [{\citenamefont {Baiutti}\ \emph {et~al.}(2015)\citenamefont
  {Baiutti}, \citenamefont {Logvenov}, \citenamefont {Gregori}, \citenamefont
  {Cristiani}, \citenamefont {Wang}, \citenamefont {Sigle}, \citenamefont {van
  Aken},\ and\ \citenamefont {Maier}}]{Baiutti2015}%
  \BibitemOpen
  \bibfield  {author} {\bibinfo {author} {\bibfnamefont {F.}~\bibnamefont
  {Baiutti}}, \bibinfo {author} {\bibfnamefont {G.}~\bibnamefont {Logvenov}},
  \bibinfo {author} {\bibfnamefont {G.}~\bibnamefont {Gregori}}, \bibinfo
  {author} {\bibfnamefont {G.}~\bibnamefont {Cristiani}}, \bibinfo {author}
  {\bibfnamefont {Y.}~\bibnamefont {Wang}}, \bibinfo {author} {\bibfnamefont
  {W.}~\bibnamefont {Sigle}}, \bibinfo {author} {\bibfnamefont {P.~A.}\
  \bibnamefont {van Aken}},\ and\ \bibinfo {author} {\bibfnamefont
  {J.}~\bibnamefont {Maier}},\ }\bibfield  {title} {\bibinfo {title}
  {High-temperature superconductivity in space-charge regions of lanthanum
  cuprate induced by two-dimensional doping},\ }\href
  {https://doi.org/10.1038/ncomms9586} {\bibfield  {journal} {\bibinfo
  {journal} {Nat. Commun.}\ }\textbf {\bibinfo {volume} {6}},\ \bibinfo {pages}
  {8586} (\bibinfo {year} {2015})}\BibitemShut {NoStop}%
\bibitem [{\citenamefont {Sajadi}\ \emph {et~al.}(2018)\citenamefont {Sajadi},
  \citenamefont {Palomaki}, \citenamefont {Fei}, \citenamefont {Zhao},
  \citenamefont {Bement}, \citenamefont {Olsen}, \citenamefont {Luescher},
  \citenamefont {Xu}, \citenamefont {Folk},\ and\ \citenamefont
  {Cobden}}]{Sajadi2018}%
  \BibitemOpen
  \bibfield  {author} {\bibinfo {author} {\bibfnamefont {E.}~\bibnamefont
  {Sajadi}}, \bibinfo {author} {\bibfnamefont {T.}~\bibnamefont {Palomaki}},
  \bibinfo {author} {\bibfnamefont {Z.}~\bibnamefont {Fei}}, \bibinfo {author}
  {\bibfnamefont {W.}~\bibnamefont {Zhao}}, \bibinfo {author} {\bibfnamefont
  {P.}~\bibnamefont {Bement}}, \bibinfo {author} {\bibfnamefont
  {C.}~\bibnamefont {Olsen}}, \bibinfo {author} {\bibfnamefont
  {S.}~\bibnamefont {Luescher}}, \bibinfo {author} {\bibfnamefont
  {X.}~\bibnamefont {Xu}}, \bibinfo {author} {\bibfnamefont {J.~A.}\
  \bibnamefont {Folk}},\ and\ \bibinfo {author} {\bibfnamefont {D.~H.}\
  \bibnamefont {Cobden}},\ }\bibfield  {title} {\bibinfo {title} {Gate-induced
  superconductivity in a monolayer topological insulator},\ }\href
  {https://doi.org/10.1126/science.aar4426} {\bibfield  {journal} {\bibinfo
  {journal} {Science}\ }\textbf {\bibinfo {volume} {362}},\ \bibinfo {pages}
  {922} (\bibinfo {year} {2018})}\BibitemShut {NoStop}%
\bibitem [{\citenamefont {Fatemi}\ \emph {et~al.}(2018)\citenamefont {Fatemi},
  \citenamefont {Wu}, \citenamefont {Cao}, \citenamefont {Bretheau},
  \citenamefont {Gibson}, \citenamefont {Watanabe}, \citenamefont {Taniguchi},
  \citenamefont {Cava},\ and\ \citenamefont {Jarillo-Herrero}}]{Fatemi2018}%
  \BibitemOpen
  \bibfield  {author} {\bibinfo {author} {\bibfnamefont {V.}~\bibnamefont
  {Fatemi}}, \bibinfo {author} {\bibfnamefont {S.}~\bibnamefont {Wu}}, \bibinfo
  {author} {\bibfnamefont {Y.}~\bibnamefont {Cao}}, \bibinfo {author}
  {\bibfnamefont {L.}~\bibnamefont {Bretheau}}, \bibinfo {author}
  {\bibfnamefont {Q.~D.}\ \bibnamefont {Gibson}}, \bibinfo {author}
  {\bibfnamefont {K.}~\bibnamefont {Watanabe}}, \bibinfo {author}
  {\bibfnamefont {T.}~\bibnamefont {Taniguchi}}, \bibinfo {author}
  {\bibfnamefont {R.~J.}\ \bibnamefont {Cava}},\ and\ \bibinfo {author}
  {\bibfnamefont {P.}~\bibnamefont {Jarillo-Herrero}},\ }\bibfield  {title}
  {\bibinfo {title} {Electrically tunable low-density superconductivity in a
  monolayer topological insulator},\ }\href
  {https://doi.org/10.1126/science.aar4642} {\bibfield  {journal} {\bibinfo
  {journal} {Science}\ }\textbf {\bibinfo {volume} {362}},\ \bibinfo {pages}
  {926} (\bibinfo {year} {2018})}\BibitemShut {NoStop}%
\bibitem [{\citenamefont {Lee}\ \emph {et~al.}(2014)\citenamefont {Lee},
  \citenamefont {Schmitt}, \citenamefont {Moore}, \citenamefont {Johnston},
  \citenamefont {Cui}, \citenamefont {Li}, \citenamefont {Yi}, \citenamefont
  {Liu}, \citenamefont {Hashimoto}, \citenamefont {Zhang}, \citenamefont {Lu},
  \citenamefont {Devereaux}, \citenamefont {Lee},\ and\ \citenamefont
  {Shen}}]{Lee2014}%
  \BibitemOpen
  \bibfield  {author} {\bibinfo {author} {\bibfnamefont {J.~J.}\ \bibnamefont
  {Lee}}, \bibinfo {author} {\bibfnamefont {F.~T.}\ \bibnamefont {Schmitt}},
  \bibinfo {author} {\bibfnamefont {R.~G.}\ \bibnamefont {Moore}}, \bibinfo
  {author} {\bibfnamefont {S.}~\bibnamefont {Johnston}}, \bibinfo {author}
  {\bibfnamefont {Y.-T.}\ \bibnamefont {Cui}}, \bibinfo {author} {\bibfnamefont
  {W.}~\bibnamefont {Li}}, \bibinfo {author} {\bibfnamefont {M.}~\bibnamefont
  {Yi}}, \bibinfo {author} {\bibfnamefont {Z.~K.}\ \bibnamefont {Liu}},
  \bibinfo {author} {\bibfnamefont {M.}~\bibnamefont {Hashimoto}}, \bibinfo
  {author} {\bibfnamefont {Y.}~\bibnamefont {Zhang}}, \bibinfo {author}
  {\bibfnamefont {D.~H.}\ \bibnamefont {Lu}}, \bibinfo {author} {\bibfnamefont
  {T.~P.}\ \bibnamefont {Devereaux}}, \bibinfo {author} {\bibfnamefont {D.-H.}\
  \bibnamefont {Lee}},\ and\ \bibinfo {author} {\bibfnamefont {Z.-X.}\
  \bibnamefont {Shen}},\ }\bibfield  {title} {\bibinfo {title} {Interfacial
  mode coupling as the origin of the enhancement of {$T_c$} in {FeSe} films on
  {SrTiO$_3$}},\ }\href {https://doi.org/10.1038/nature13894} {\bibfield
  {journal} {\bibinfo  {journal} {Nature}\ }\textbf {\bibinfo {volume} {515}},\
  \bibinfo {pages} {245} (\bibinfo {year} {2014})}\BibitemShut {NoStop}%
\bibitem [{\citenamefont {Kane}\ and\ \citenamefont
  {Lubensky}(2014)}]{KaneLubensky2014}%
  \BibitemOpen
  \bibfield  {author} {\bibinfo {author} {\bibfnamefont {C.~L.}\ \bibnamefont
  {Kane}}\ and\ \bibinfo {author} {\bibfnamefont {T.~C.}\ \bibnamefont
  {Lubensky}},\ }\bibfield  {title} {\bibinfo {title} {Topological boundary
  modes in isostatic lattices},\ }\href {https://doi.org/10.1038/nphys2835}
  {\bibfield  {journal} {\bibinfo  {journal} {Nat. Phys.}\ }\textbf {\bibinfo
  {volume} {10}},\ \bibinfo {pages} {39} (\bibinfo {year} {2014})}\BibitemShut
  {NoStop}%
\bibitem [{\citenamefont {Trugman}(1988)}]{Trugman1988}%
  \BibitemOpen
  \bibfield  {author} {\bibinfo {author} {\bibfnamefont {S.~A.}\ \bibnamefont
  {Trugman}},\ }\bibfield  {title} {\bibinfo {title} {Interaction of holes in a
  {H}ubbard antiferromagnet and high-temperature superconductivity},\ }\href
  {https://doi.org/10.1103/PhysRevB.37.1597} {\bibfield  {journal} {\bibinfo
  {journal} {Phys. Rev. B}\ }\textbf {\bibinfo {volume} {37}},\ \bibinfo
  {pages} {1597} (\bibinfo {year} {1988})}\BibitemShut {NoStop}%
\bibitem [{\citenamefont {Br{\"u}gger}\ \emph {et~al.}(2006)\citenamefont
  {Br{\"u}gger}, \citenamefont {K{\"a}mpfer}, \citenamefont {Moser},
  \citenamefont {Pepe},\ and\ \citenamefont {Wiese}}]{Bruegger2006}%
  \BibitemOpen
  \bibfield  {author} {\bibinfo {author} {\bibfnamefont {C.}~\bibnamefont
  {Br{\"u}gger}}, \bibinfo {author} {\bibfnamefont {F.}~\bibnamefont
  {K{\"a}mpfer}}, \bibinfo {author} {\bibfnamefont {M.}~\bibnamefont {Moser}},
  \bibinfo {author} {\bibfnamefont {M.}~\bibnamefont {Pepe}},\ and\ \bibinfo
  {author} {\bibfnamefont {U.-J.}\ \bibnamefont {Wiese}},\ }\bibfield  {title}
  {\bibinfo {title} {Two-hole bound states from a systematic low-energy
  effective field theory for magnons and holes in an antiferromagnet},\ }\href
  {https://doi.org/10.1103/PhysRevB.74.224432} {\bibfield  {journal} {\bibinfo
  {journal} {Phys. Rev. B}\ }\textbf {\bibinfo {volume} {74}},\ \bibinfo
  {pages} {224432} (\bibinfo {year} {2006})}\BibitemShut {NoStop}%
\end{thebibliography}%

\end{document}